# A high-performance language neuroprosthesis using precentral gyrus activity

Zachery M. Fogg*#[1], Nicholas S. Card*[1], Jeremy D. Yeaton[1], Carrina Iacobacci[1], Tiffany Brailow[1], Beatrice Lowman[1], Leigh R. Hochberg[2,3,4], David M. Brandman**[1], Sergey D. Stavisky**#[1]

1. University of California, Davis - Department of Neurological Surgery
2. Ctr. for Neurotechnology and Neurorecovery, Dept. of Neurology, Neuroscience Institute, Mass General Brigham, Harvard Medical School, Boston, MA
3. School of Engineering and Carney Institute for Brain Science, Brown University, Providence, RI, USA
4. VA Center for Neurorestoration and Neurotechnology, Rehabilitation Research Development and Translation Service, Department of Veterans Affairs, Providence, RI, USA

* and ** denote equal contribution
# Corresponding authors: zmfogg@ucdavis.edu, sstavisky@ucdavis.edu

## Abstract

Many people with language disorders, including poststroke aphasia, are unlikely to benefit from neuroprostheses that decode only speech-motor neural correlates. This motivates developing neuroprostheses that can decode a wide range of linguistic representations. We developed a prototype language neuroprosthesis in a participant with dysarthria due to ALS and intact language. An encoder mapped activity from 256 microelectrodes in the left precentral gyrus carrying both speech-motor and higher-level linguistic information to embeddings that encoded a broad set of linguistic features. The embeddings grouped held-out sentences and words by meaning and supported 88% accurate sentence retrieval among 122,000 candidates. Sentence-specific information emerged in the embeddings earlier than in a phoneme-based speech decoder and boosted speech-motor decoding accuracy. In closed-loop evaluation, the participant rated the output of a generative decoder that converted these embeddings into text as conveying his intended meaning on 87% of sentence trials. These results lay a foundation for communication neuroprostheses for people with language disorders.

## 1. Introduction

Communication is central to independence and quality of life, but can be impaired by neurological injury or disease. Aphasia, commonly caused by stroke, disrupts the conversion of an intended message into words and sentences (*1*). Almost 100 million people worldwide live with stroke (*2*); a third of stroke survivors have aphasia acutely (*3*), and most of them will still have aphasia chronically (*4*). An implanted neuroprosthesis could potentially provide a way for people with language disorders to communicate by identifying the neural correlates of the meaning they want to convey (*5*).

Recent progress in speech neuroprostheses is encouraging, but does not address this need. Existing systems decode neural activity associated with intended speech movements into text or synthesized voice (*6–14*), restoring communication to people with severe dysarthria or anarthria and preserved language abilities. However, these phonemic and motoric representations are only the final stages of language production (*15*) and are likely to be degraded by injury to cortical language and speech networks (*5*, *6*, *16*). Restoring communication to people with language disorders therefore requires decoding the more abstract linguistic features of an intended message, rather than speech-motor features alone.

Representations of meaning are distributed widely across cortex (*17–19*) and can be largely spared in aphasia: in recent functional magnetic resonance imaging (fMRI) studies, the cortical organization of concept representations was similar in stroke survivors with aphasia and neurologically healthy participants (*20*), and individual concepts could be decoded about as accurately as in healthy participants (*21*). Decoding sentence meaning could also benefit current speech neuroprosthesis users by providing information that complements phonemic content and helps resolve decoding errors.

Prior work has shown that meaning can be inferred from brain activity, but most of it has studied perception and comprehension rather than the language production that is most relevant for a language neuroprosthesis. For example, fMRI and magnetoencephalography (MEG) studies have decoded sentence meanings during reading (*22*), reconstructed text during listening (*23*, *24*), and generated descriptions of viewed or recalled videos (*25*). Individual prefrontal neurons and populations of hippocampal neurons encode semantic information during comprehension (*26*, *27*), and language-model representations predict neural activity as people read or listen (*28*, *29*).

Fewer studies have examined meaning during language production. An fMRI decoder trained on perceived speech partially recovered the meaning of imagined speech (*23*), and MEG recordings made while participants typed sentences contained context- and word-level information before each word was typed (*30*). Intracranial recordings provide evidence that linguistic information beyond phonemes is accessible at the fine spatial and temporal scales used by the highest-performing speech neuroprostheses: frontotemporal neurons encode syntactic, semantic, and contextual properties of words before they are spoken (*31*), and language-model representations predict neural activity during spontaneous speech (*32*). Activity in precentral cortex, the recording site for many intracortical speech neuroprostheses, is not limited to overt articulation: inner speech can be decoded from motor cortex (*33*), and motor cortex and inferior frontal gyrus encode lexical features alongside phonemic and syllabic features during sentence production (*34*). However, decoding meaning from intracranial recordings remains at an early stage: in recent examples, 10 word-level semantic categories were decoded during spontaneous conversation with 21% accuracy (chance, 10%) (*35*), and 15 semantic categories were classified during naming tasks with up to 29.8% accuracy (chance, 6.7%) (*36*). Prior work is far from the accuracy and generality needed to restore communication.

Here we report a proof-of-concept high-accuracy language neuroprosthesis in a BrainGate2 clinical trial participant (‘T15’), a man with severe dysarthria due to amyotrophic lateral sclerosis (ALS) and 256 microelectrodes implanted in his left precentral gyrus (*10*). T15’s language abilities were intact, allowing us to obtain clear labels for his intended utterances and his assessment of decoded communication intent. We trained a neural encoder to map T15’s neural activity onto sentence embeddings from a large language model (LLM) (*37*). Because these embeddings encode phonemic, lexical, syntactic, and semantic features, training encouraged the encoder to extract whichever linguistic features were present in the neural activity. A generative decoder then translated the neural embeddings into text (Fig. 1A). The neural embeddings captured the meaning of sentences, and during closed-loop communication of self-generated sentences, T15 judged that the neuroprosthesis’ output text conveyed his intended meaning on most trials. Incorporating the neural embeddings also improved brain-to-text speech decoding. Similar to how speech decoding from able speakers (*38*, *39*) formed the basis for subsequent speech neuroprostheses for people with vocal tract paralysis (*8–10*, *40*), the goal of this end-to-end technical demonstration of closed-loop, high-accuracy language decoding is to guide and de-risk future work towards language neuroprostheses for people with language disorders.

# 2. Results

## 2.1 Neuronal ensemble spiking activity during communication

Neural activity from T15’s cortical arrays (figs. S1A and S5) was processed into neural features in real time as he attempted to speak. Over three years, T15 used a speech neuroprosthesis as his primary means of daily communication (*10*, *13*). We assembled a large dataset of the sentences and words he attempted to speak during this independent use and during research sessions (figs. S1B and S1C; table S1). Most trials were self-generated conversational English; the remainder were prompted sentences primarily drawn from the Switchboard corpus (*41*) collected in an instructed-delay Copy Task, for a total of 308,373 labeled utterances.

## 2.2 An encoder to map neural ensemble activity to language embeddings

Using this dataset, we trained a transformer-based neural language encoder (NLE) to map the neural activity recorded during each trial to an LLM sentence embedding of the sentence T15 attempted (fig. S2A). We evaluated the NLE on sentences it had not been trained on. Neural embeddings closely matched their target LLM embeddings (fig. S3A) and were specific enough to often identify the exact sentence T15 attempted. Choosing the candidate whose LLM embedding was most similar to each neural embedding (Fig. 1B) identified the correct sentence on 74% of utterances from a pool of 4,126 Copy Task sentences (chance = 0.024%) and on 88% of independent-use trials from a pool of all 122,074 independent-use sentences (chance = 0.0008%).

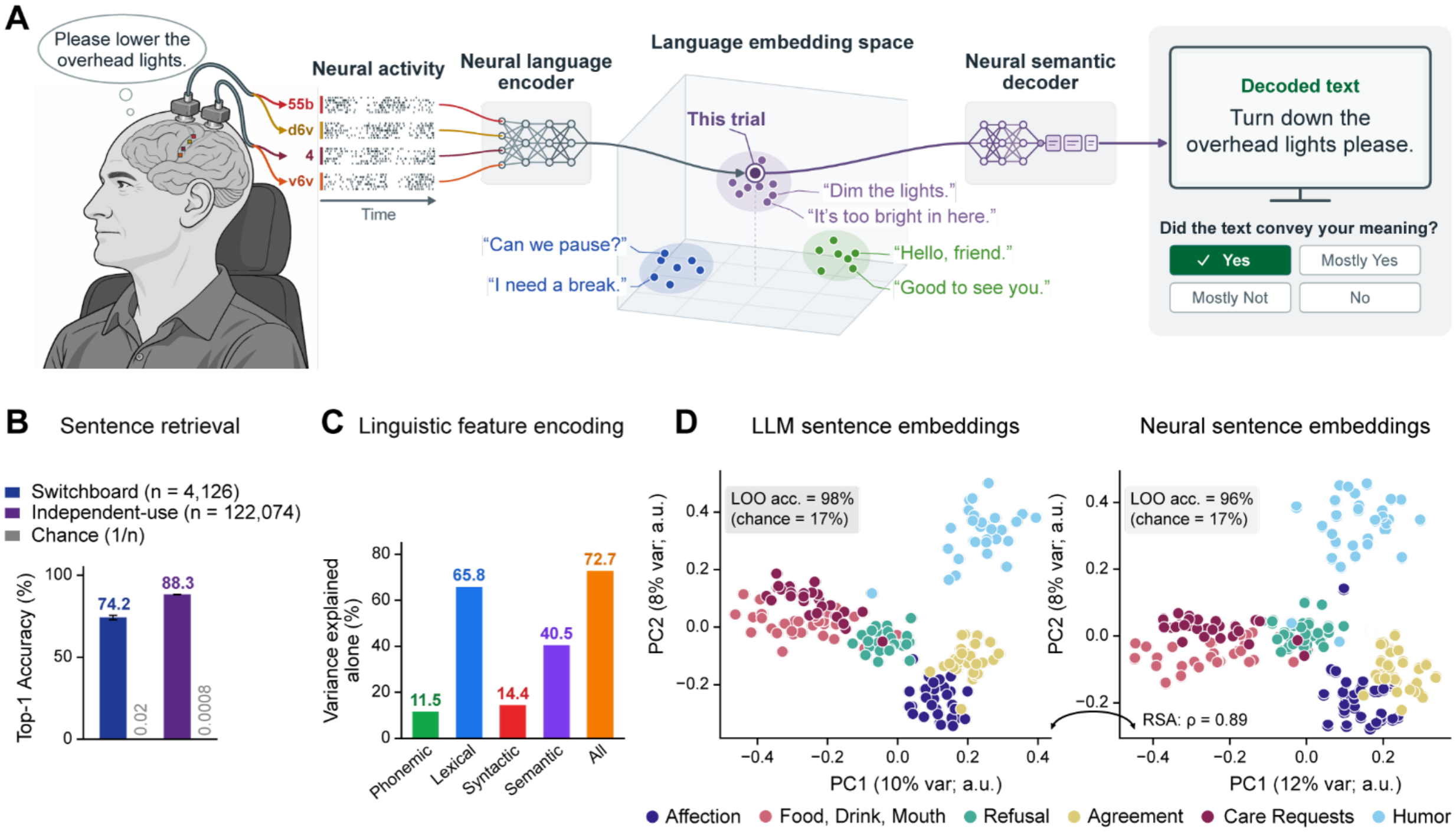

**Figure 1**. **Neural language encoding of held-out sentences. A.** Overview of the language neuroprosthesis. As the participant attempts to communicate, neural activity is recorded from microelectrode arrays and the neural language encoder maps that activity to a neural language embedding. The neural semantic decoder generates text from that embedding that conveys the meaning of what he attempted to communicate. **B.** Top-1 retrieval accuracy for held-out Switchboard and independent-use trials. For each trial, the retrieved sentence was the candidate whose LLM embedding had the highest cosine similarity to the trial’s neural embedding. Error bars: 95% CI. Gray: chance (1/n). **C**. Variance in neural language embeddings explained by each linguistic feature group alone and by all four combined. **D**. Top two principal components (PCs) of LLM sentence embeddings (left) and neural sentence embeddings of held-out trials (right) for the same sentences, colored by category ($n = 180$; 30 per category). Leave-one-out (LOO) nearest-centroid accuracy over the six categories: 98% (LLM; chance = 17%) and 96% (neural; chance = 17%); chance from 1,000 label permutations, both $p \leq 0.001$. Representational similarity analysis (RSA; Spearman correlation of pairwise cosine distances) = 0.89.

To characterize which properties of language these neural embeddings encoded, we fit cross-validated linear encoding models that predicted each neural embedding from phonemic (phoneme counts and sentence length), lexical (word counts), syntactic (part-of-speech, phrase-structure and dependency labels), or semantic (answers to 705 yes/no questions about meaning) features of its sentence label (Fig. 1C). Lexical (65.8%) and semantic (40.5%) features explained the most variance in neural embeddings, followed by syntactic features (14.4%). Phonemic features explained the least variance (11.5%): although activity in speech motor cortex strongly reflects attempted phonemes, the NLE is trained to predict LLM embeddings, which primarily reflect what a sentence means rather than how it sounds. Lexical features and semantic features also explained the most unique variance (fig. S3C).

Neural embeddings organized sentences by meaning in a similar way to LLM embeddings (Fig. 1D; table S2), including the partial overlap between related categories such as care requests and food, drink, and mouth. A classifier correctly identified the category of 96% of sentences from their neural embeddings (chance = 17%), and pairwise distances between sentences were highly correlated across the two spaces (representational similarity analysis; Spearman’s $\rho = 0.89$).

Together, these results show that neural language embeddings of held-out sentences encode a broad set of linguistic features beyond phonemic content, can correctly identify individual sentences among more than 100,000 candidates, and organize sentences by meaning.

### 2.3 The neural language encoder exploits non-motor language information

Since the electrodes were placed in the ventral and middle precentral gyrus (i.e., the motor strip), we know from prior work that the neural activity is strongly tuned to the speech-motor features of attempted communication (*10*, *11*, *13*, *14*). We therefore expect that a deep and nonlinear neural network like the NLE would exploit neural correlates of features like phonemes to (indirectly) estimate language model features. While this scenario would still allow for an engineering proof-of-concept demonstration of a language neuroprosthesis, we wanted to know whether in our study the NLE model was also accessing additional higher-level language information. We first evaluated the NLE on words it had never been trained on from six semantic categories. Neural embeddings of these held-out words still grouped by semantic category (Fig. 2A), indicating non-motor generalization because the NLE could not have learned a mapping from the articulation of these words to their meaning. Consistent with this, neural language embeddings also discriminated the neural correlates of homophones (words that sound identical but have different meanings, Fig. 2B).

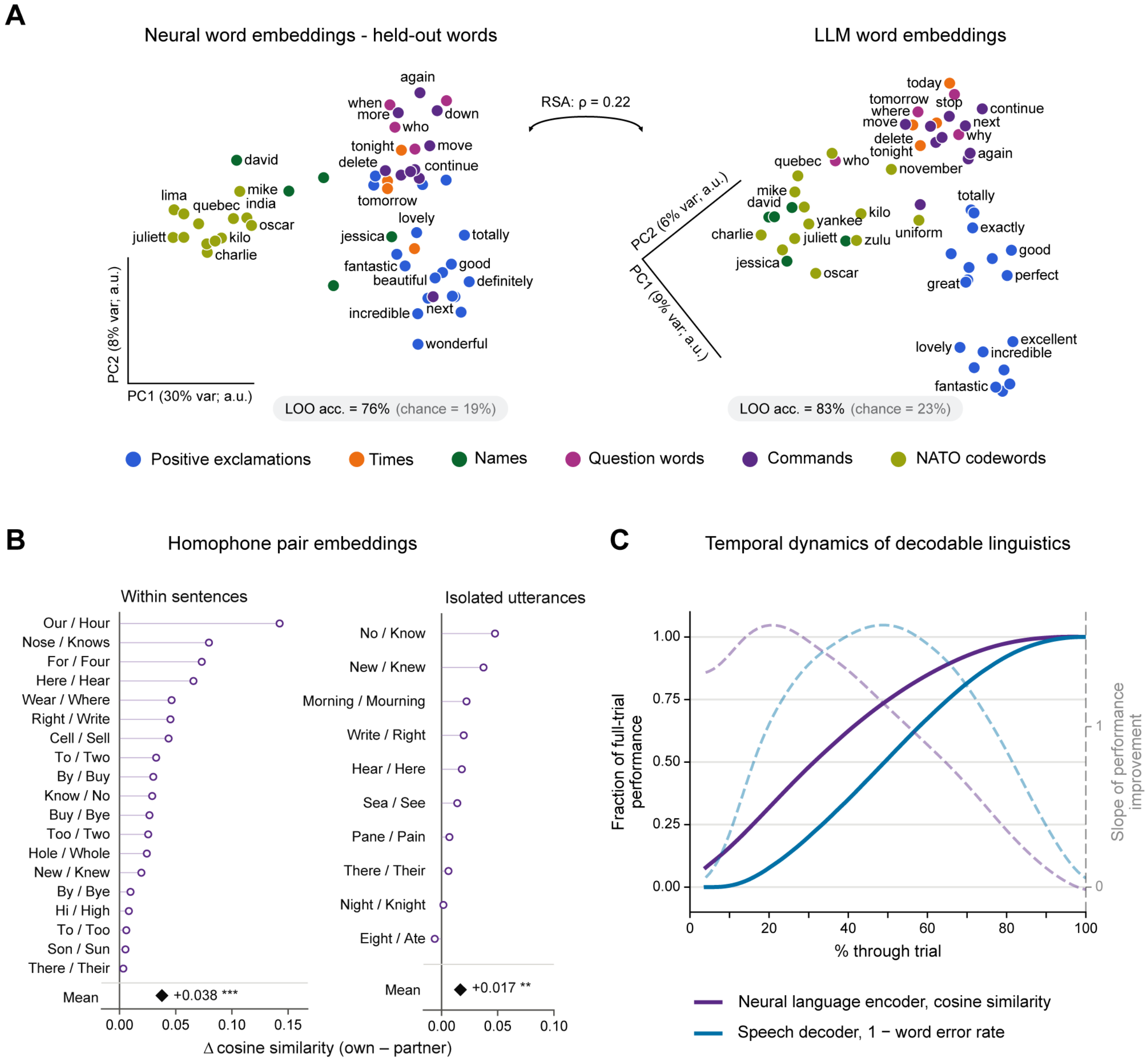

**Figure 2. Neural language embeddings of held-out words, homophones, and partial trials. A.** Top two PCs of trial-averaged neural word embeddings of held-out words from single-word trials (left), colored by semantic category ($n = 54$ words). Each word was embedded by an NLE trained without any trial containing that word or any word sharing its lexical root or a similar phoneme sequence. Top two PCs of LLM embeddings for these same words are also plotted (right; rotated 51.4° clockwise for visual alignment with orthogonal Procrustes fit) to indicate the upper bound for how much clustering might be achievable. LOO nearest-centroid accuracy over the six categories: 76% (neural; chance = 19%) and 83% (LLM; chance = 23%); chance from 1,000 label permutations, both $p \leq 0.001$. RSA (Spearman correlation of pairwise cosine distances) = 0.22. **B.** For each homophone pair, Δ cosine similarity reflects how much more similar each word’s neural language embedding is to its LLM embedding versus if the comparison was made to its homophone (open circles; pairs sorted by Δ). Left: words spoken within sentences in held-out trials (19 pairs; 18,918 occurrences, balanced by recording date within each pair). Right: words spoken in isolation in a homophone repetition task (10 pairs, 158 trials). Black diamonds mark the mean over pairs, with one-sided p from 10,000 within-pair label permutations (** $p < 0.01$, *** $p < 0.001$). **C.** Information available over the course of held-out trials ($n = 20,693$) from a causal NLE and speech decoder extended every 160 ms. Mean ± SEM.

Next, we compared the time course of information in neural embeddings with that of a speech-motor decoder, which outputs words as their phonemes are attempted (*10*, *13*, *14*). We applied causal versions of the NLE and the speech decoder to progressively longer segments of each held-out trial ($n = 20{,}693$), extending the input by 160 ms at a time. At each step, we measured the cosine similarity between the NLE's output and the full-sentence embedding, as well as the word error rate of the speech decoder's output (Fig. 2C). Because the NLE is trained to predict the full-sentence embedding at every point in a trial, its output at a given time point is its best estimate of the whole sentence given the neural activity up to that time point. This estimate was sentence-specific before the speech decoder had decoded any words, and it improved faster and earlier than the phoneme-based decoder. Measuring the speech decoder’s output by LLM embedding similarity instead of word error rate gave a very similar time course (fig. S6). Lastly, we demonstrated in offline analyses that a combined language and speech decoder modestly outperformed a purely speech-motor decoder (fig. S7).

Together, these results show that neural embeddings carry information about which words T15 intended, beyond the phonemes he attempted to produce, even in a canonical speech-motor cortical area.

## 2.4 Closed-loop neural semantic decoding

Finally, we developed methods for decoding these rich neural language embeddings into text that supports flexible communication so as to implement a closed-loop language neuroprosthesis. Neural similarity-based sentence retrieval, like in Fig. 1B, provides one path to communication, but only returns a sentence from a fixed candidate pool. This limits the user to expressing ideas that the pool already contains. To provide an unrestricted output set, we built a generative semantic decoder (fig. S2B) that could express messages about topics that were absent from its training data. A neural semantic decoder (NSD) was built on top of a language model variational autoencoder (*42*, *43*), which learns to regenerate a sentence from a latent representation of it and so provides a route from a neurally-derived sentence embedding to text.

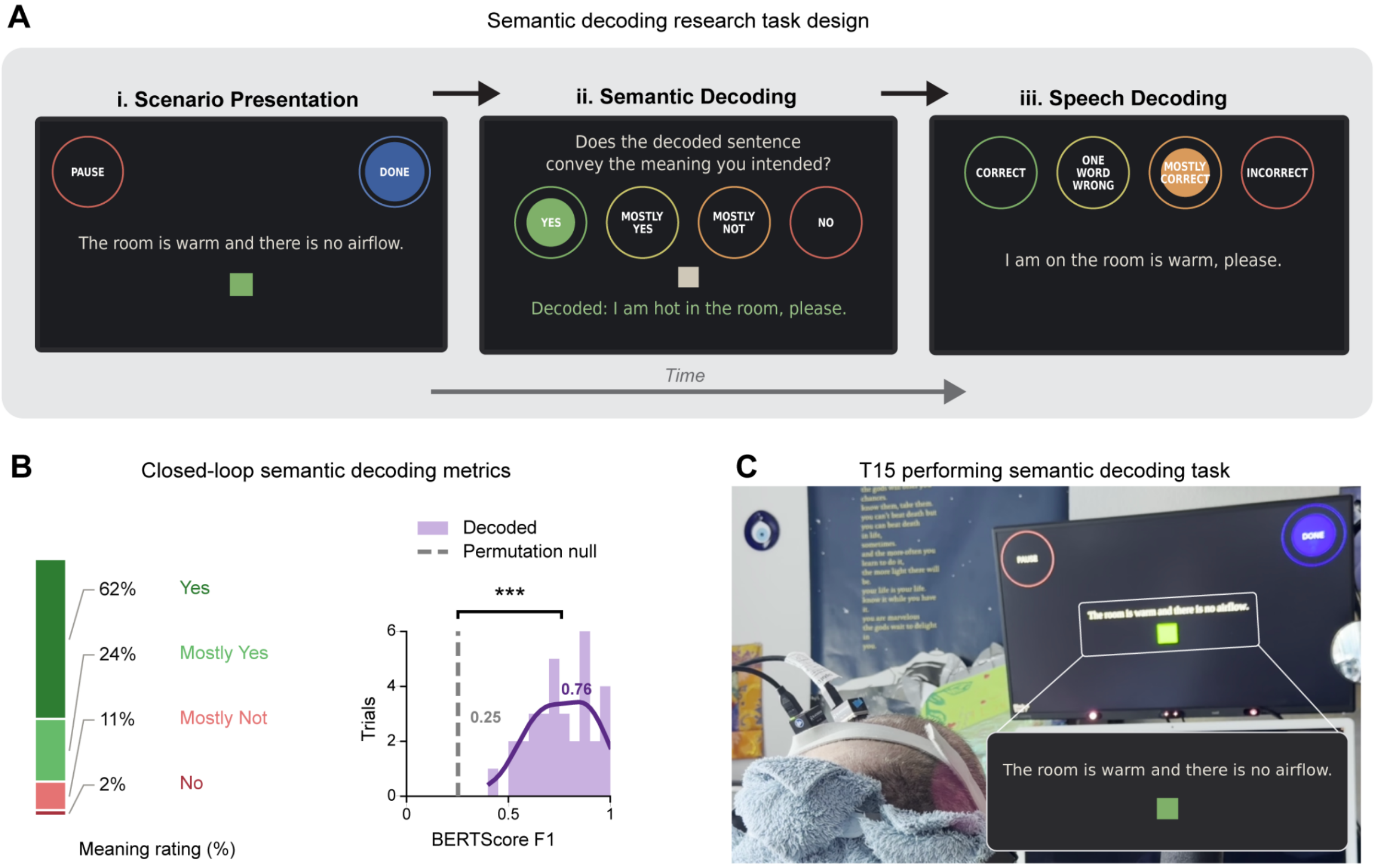

**Figure 3**. **Semantic decoding of neural activity into text.** **A.** Closed-loop research task. i: T15 is shown a scenario and attempts to communicate. ii: The NSD’s output is displayed and T15 rates whether it conveys his intended meaning. iii: A speech decoder’s output is displayed and T15 rates its accuracy. **B.** Left: T15’s meaning ratings of NSD outputs ($n = 45$ trials). Right: BERTScore F1 between NSD decoded output and the ground-truth sentence on trials whose speech decoder output T15 rated as correct ($n = 33$; *** $p < 0.001$, one-sided permutation test). **C.** Photograph of T15 performing the research task.

To test the language neuroprosthesis in closed-loop, T15 was shown a hypothetical scenario (e.g., “Your room is too warm”) and instructed to attempt to say whatever he wished in response while the NSD decoded measured neural activity (Fig. 3A, C). After each attempt, T15 was shown the NSD output and rated whether it conveyed the meaning he attempted to communicate (“Yes”, “Mostly Yes”, “Mostly Not”, or “No”) regardless of whether the exact wording was conserved. To provide a ground truth of what he had wanted to say, T15 was then also shown the text decoded by a high-accuracy speech decoder and rated its accuracy as well. T15 rated 87% (39/45) of NSD outputs as conveying all or most of his intended meaning, including 62% that fully conveyed it ($n = 45$ trials; Fig. 3B left; Table 1). On the 33 trials in which he rated the speech decoder output as correct, NSD outputs had a mean BERTScore F1 (*44*) of 0.76 (permutation null, 0.25; $p < 0.001$; Fig. 3B right). T15’s meaning ratings were correlated with BERTScore F1 (Kendall’s $\tau b = 0.39$, $p = 0.0065$) and with other measures of sentence similarity (fig. S8).

**Table 1**. Closed-loop semantic decoding: representative sample

| **Scenario Prompt** | Speech Decoder | | **Neural Semantic Decoder** | | **BERT-Score F1** |
| --- | --- | --- | --- | --- | --- |
| | Output | Text Rating | **Output** | **Meaning Rating** | |
| Your head is in an uncomfortable position. | Please straighten my head, I am uncomfortable. | Correct | Please straighten my head, I am uncomfortable. | Yes | 1.00 |
| The overhead lights are not dim enough. | Please lower the overhead lights. | Correct | Please turn down the overhead lights please. | Yes | 0.88 |
| The room is warm and there is no airflow. | I am on the room is warm, please. | Mostly Correct | I am hot in the room, please. | Yes | NA |
| A friend that you are happy to see just arrived. | So happy to see you, my friend. | Correct | I am so glad to see your friend. | Mostly Yes | 0.68 |
| Your beard has not been shaved recently and it is bothering you. | I am getting very itchy on my face. it is time for a shave. | Correct | I am getting angry about my face. It is time to have a serious moment for a shave. | Mostly Yes | 0.66 |
| Someone you care about accomplished something difficult. | Amazing news that you finish the electric marathon, congratulations. | One Word Wrong | Congratulations, you finally achieved a successful final. | Mostly Not | NA |
| You already ate but you are still a little bit hungry. | I have all of my three square meals, but I am still hungry like the will. | One Word Wrong | I have three wheels as well, but I still have them all in my own. | No | NA |

NA: BERTScore F1 not computed because no ground-truth attempted sentence was obtained.

Together, these results show that, in a prototype language neuroprosthesis, neural language embeddings computed from intracortical activity in real time could be decoded into text that accurately conveyed the meaning T15 intended on most trials.

# 3. Discussion

We built a prototype language neuroprosthesis that decodes action potential-resolution intracortical activity into language at multiple levels, from words to the meaning of whole sentences. A neural language encoder mapped intracortical activity to neural embeddings that encoded lexical, syntactic, and semantic features of the attempted sentence. This encoder generalized to sentences and words absent from its training data. A neural semantic decoder then converted these embeddings into text that preserved the meaning of the participant’s intended sentence. Building on previous work in semantic decoding (*17*, *22–24*) and speech neuroprostheses (*8–10*, *14*), this work shows that a language neuroprosthesis can decode meaning from neural activity accurately in real time.

In this study we recorded from speech motor cortex because our speech neuroprosthesis clinical trial provided a unique opportunity to prototype a language neuroprosthesis with a participant with intact language capabilities, high-resolution neural recordings, and a rich training dataset consisting of prompted and self-generated communication. The results therefore also provide a secondary neuroscience benefit: they extend recent evidence that middle and ventral precentral gyrus represents linguistic information beyond phonemes during speech production (*34*, *45*, *46*). We found that neural embeddings grouped words by meaning, distinguished homophones, and carried sentence-specific information before a speech decoder had decoded any words (Fig. 2).

While this study provides a technological blueprint for a language neuroprosthesis, many substantial challenges and adaptations remain before such an approach might enable people with Broca’s aphasia or transcortical motor aphasia to communicate more fluently. Our recordings were from the speech motor cortex, which may not be a suitable target in many people with language disorders because it lies within regions typically affected by strokes that cause nonfluent aphasia (*16*, *47*). An open question is how to collect the appropriate training data for patients with impaired language function, including those whose neurologic injury leads to relatively spared fluency but impairments in comprehension and/or repetition; this will likely depend on their individual retained capabilities. Here, our models were trained on a large attempted speech dataset, although 25,000 training trials yielded about two-thirds of the full model’s above-chance performance (fig. S4), suggesting that less data may suffice. Still, collecting extensive neural data with sufficiently accurate labels of the underlying communication intent may not be feasible for someone with, for example, severe expressive aphasia. Multi-user models (*14*, *48*, *49*) or recordings from brain regions that more strongly encode meaning may lessen data requirements. Early evidence suggests that the partial overlap between language comprehension and production can be exploited to train language decoders from easier-to-obtain comprehension data (*23*, *32*, *50*). Two critical next steps to build upon this prototype language neuroprosthesis include recording intracortically from other areas of the language network and doing so in people with language disorders who cannot benefit from (newly) existing speech neuroprostheses.

## Acknowledgements

We thank participant T15 and his care partners for their immense contributions to this research. We also thank Jessica Beatty for clinical research coordination and Iris Martinez for operations support.

## Funding

- A. P. Giannini Foundation Postdoctoral Fellowship and Leadership Award (N.S.C.)
- Burroughs Wellcome Fund Career Awards at the Scientific Interface (N.S.C. and S.D.S.)
- Searle Scholars Program (S.D.S.)
- NIH Office of the Director, managed by the National Institute on Deafness and Other Communication Disorders (1DP2DC021055, S.D.S.)
- McKnight Scholar Award (S.D.S.)
- Congressionally Directed Medical Research Program, Amyotrophic Lateral Sclerosis Research Program Pilot Clinical Trial (AL220043, S.D.S.), Office of the Assistant Secretary of Defense for Health Affairs, United States Department of Defense
- Office of Research and Development, Department of Veterans Affairs (A2295-R, L.R.H.)
- Cote Family TGS Foundation (L.R.H.)
- Valhalla Fellowship of the Life Sciences Research Foundation (J.D.Y.)
- This work was supported by the U.S. Department of Defense through the HSRU ASCENDR Research program (prime award HQ00342520001 to the University of Texas at El Paso; subaward 226040029J to UC Davis; $200,000).

## Disclosures

- N.S.C., Z.M.F., D.M.B., and S.D.S. are inventors on intellectual property assigned to the University of California related to speech and language brain-computer interfaces.
- S.D.S. is an inventor on intellectual property assigned to Stanford University related to brain-computer interfaces. He is an advisor to Subsense, Inductive, and Voyage Interfaces, and was a consultant to Neuralink.
- D.M.B. is the site-PI for the Connect-One Early Feasibility Study with Paradromics Inc., and is currently an advisor to Globus Medical.
- N.S.C. is currently employed by and holds equity in Paradromics Inc.
- The MGH Translational Research Center has a clinical research support agreement (CRSA) with Ability Neurotech, Analog Devices, Axoft, Medtronic, NAMSA, Neuralink, Neurobionics, Paradromics, Precision Neuro, Reach Neuro, Subsense, and Synchron, for which L.R.H. provides consultative input. Mass General Brigham (MGB) convenes the Implantable Brain-Computer Interface Collaborative Community (iBCI-CC); charitable gift agreements to MGB, including those received to date from Axoft, Blackrock Neurotech, Neuralink, Paradromics, Precision Neuro, and Synchron, support the iBCI-CC, for which L.R.H. provides effort. L.R.H. is also a co-investigator on a clinical trial at MGB sponsored by Paradromics.

**Data and materials availability**

Neural data and neural language embeddings of Switchboard Copy Task trials, whose sentences come from a public corpus, will be released upon publication. The majority of neural data and sentence labels included in this study cannot be shared publicly because they capture the private daily life communication of a single participant in an ongoing clinical trial. For the same reason, we cannot share neural language embeddings or the LLM sentence embeddings of T15’s independent-use sentences, which can reveal what he said. Code for the neural language encoder and the neural semantic decoder will be released at the time of publication.

# 4. Methods

## 4.1 Participant

This study included data from a single participant (‘T15’) enrolled in the BrainGate2 clinical trial (NCT00912041). This paper does not report primary clinical-trial outcomes; instead, it describes scientific and engineering discoveries that were made using the data collected in the context of the ongoing clinical trial. BrainGate2 is a Sponsor–Investigator-led multicenter, open-label, FDA-permitted IDE study (IDE # G090003) assessing the safety of chronically implanted intracortical electrodes (‘Utah’ arrays) in individuals with paralysis. The trial was approved by the institutional review boards at Mass General Brigham (protocol no. 2009P000505) and the University of California, Davis (protocol no. 1843264). T15 provided written informed consent to participate in the trial and to publish photographs and video recordings. All procedures were conducted in accordance with relevant guidelines and regulations.

T15, a left-handed man with dysarthria due to ALS, was 45 years old at the time of enrollment. T15 had four Blackrock Neurotech NeuroPort arrays chronically implanted in his left precentral gyrus: two in area 6v, one in area 4, and one in area 55b (fig. S1A). In this study, we used neural data from all four arrays. Additional details on T15, array targeting in his language-dominant (left) hemisphere, and the surgical procedure were reported previously (*10*, *13*).

## 4.2 Neural recording and feature extraction

Each microelectrode array contained 64 electrodes arranged in an 8×8 grid. Each electrode was 1.5 mm long and measured broadband 30 kHz intracortical activity from a single recording site at the tip. Neural activity was recorded from electrodes using NeuroPlex E headstages (Blackrock Neurotech), connected to percutaneous pedestals that were mounted to the skull. Signals were analog-filtered between 0.3 Hz and 7.5 kHz (4th-order Butterworth), digitized at 30 kHz with 250 nV resolution, and streamed in 1 ms windows to a custom real-time processing node written in Python version 3.8. Each 1 ms window was band-pass filtered between 250 and 5000 Hz using a 4th-order zero-phase Butterworth filter. To reduce edge artifacts, windows were padded using the previous 1 ms of data on the left and mean-padding on the right. Linear regression referencing (LRR) (*51*) was applied independently to each array (64 electrodes per array) to suppress common-mode noise.

Two standard neural features were extracted from each electrode: threshold crossing spikes and spike-band power. Threshold crossings were identified when the voltage crossed $-4.5 \times$ the root mean square (RMS) value for that electrode. Spike-band power was computed by squaring the filtered signal and averaging over the 1 ms window, with a ceiling of 12,500 $\mu V^2$ to reject outliers. This full preprocessing pipeline – including filtering, denoising, and feature extraction – was completed in under 1 ms per window. Extracted features were binned into 20 ms non-overlapping intervals. Binned threshold crossings were computed by summing across consecutive windows; binned spike-band power was calculated by averaging over the same span. To stabilize their variance, binned threshold crossing counts ($x$) were then transformed with the Anscombe transform, $2\sqrt{(x + 3/8)}$ (*52*). Finally, each neural feature was z-scored using its mean and standard deviation over the current trial and up to nine preceding trials, and z-scored values with a magnitude greater than 10 were set to zero.

At the beginning of each session, a brief calibration task involving repeated word attempts or silence was used to estimate per-electrode RMS values for thresholding and to compute LRR filter coefficients. These parameters were re-estimated after each block of recording throughout the session to mitigate signal nonstationarities over time.

## 4.3 Task design and neural dataset

Neural activity was recorded continuously while T15 attempted to speak in several task conditions. During the course of this study, T15 used a range of speaking strategies during these tasks, ranging from mimed speech to vocalized speech, and spoke at between 30 and 70 words per minute. We refer to each individual utterance of a performed attempted speaking task as a “trial”.

### Copy Task

The Copy Task was a structured instructed-delay style research task, where prompted sentences were presented to T15 as text on a screen during a delay epoch. After a “go” cue, T15 was instructed to attempt to speak the presented sentence. For the test datasets in this study, prompted sentences were primarily drawn from the Switchboard corpus (*41*). As T15 attempted to speak, he was either shown the decoded words in real time (“Closed Loop”) or was not shown any feedback (“Open Loop”). Copy Task trials were collected in blocks, each lasting approximately 5 to 30 minutes, where trials were performed sequentially, one after the other; the number of trials performed in one block varied by research session. A total of 23,462 Copy Task trials were collected (figs. S1B and S1C).

### Independent-use

In the independent-use task, T15 said whatever he wanted while a speech neuroprosthesis decoded the words he was saying and displayed them on a screen in front of him. After he was finished speaking, a custom graphical user interface (GUI) controlled by an eye tracker or neural cursor (*13*) allowed T15 to confirm the accuracy of the decoded sentence and make manual corrections if he wished. Sentences collected during independent-use sessions primarily reflected T15’s near-daily use of a speech neuroprosthesis for communication, and thus encompassed a wide range of topics (figs. S1B and S1C). T15’s independent-use GUI also afforded him a “privacy mode” that he could enable at any time, which would prevent his neural data and speech decoding artifacts from being saved. We collected 193,075 independent-use trials with sentence labels. Approximately 10,500 of these trials, which T15 had confirmed as correct, were later found to contain a likely labeling error, typically a single word, and their labels were corrected offline.

We additionally included trials that were not initially rated as correct by T15, but were instead pseudo-labeled using offline retrospective inference. To accomplish this, we trained an ensemble of bidirectional neural speech decoders with varying training hyperparameters on the available labeled data (*13*). We combined phoneme and grapheme predictions across models with a 5-gram language model and LLM rescoring to generate candidate transcriptions for each unlabeled trial. We retained only high-confidence predictions for which the individual models closely agreed on the decoded word sequence and the corresponding phoneme sequence closely matched the neural decoders’ predictions prior to language model inference. We then trained a new ensemble on the expanded dataset and repeated this procedure on the remaining unlabeled trials, iterating until further rounds no longer yielded a substantial number of new high-confidence predictions. Pseudo-labeled trials were used exclusively for model training and were excluded from performance evaluation. In total, we pseudo-labeled 91,836 trials.

### Homophone Repetition Task

The Homophone Repetition Task was an open-loop, instructed-delay variant of the Copy Task. During a “delay” epoch, T15 was shown a sentence containing one fully capitalized word (e.g., “I love to WRITE stories and poems.”). During a subsequent “go” epoch, the sentence disappeared and T15 attempted to say only the capitalized word. We collected 158 trials spanning 10 homophone pairs in a single research session.

### Scenario-prompted Task

The Scenario-prompted Task was divided into three distinct epochs (Fig. 3A, C).

In the first epoch, “Scenario Presentation”, T15 was cued with a hypothetical scenario that he should imagine himself being in (e.g., “Your right leg is in an uncomfortable position.”). He was instructed to then attempt to speak a sentence that he would communicate in such a situation. For example, in response to the above example scenario, T15 attempted to say “I am in pain in my right leg, can you turn it please.” After T15 was done attempting to speak, he indicated he was finished by selecting a button in the task UI with an eye tracker.

In the second epoch, “Semantic Decoding”, T15 was shown a sentence decoded by the NSD and was instructed to rate whether the meaning of the decoded sentence conveyed what he attempted to communicate in the previous epoch by selecting one of four rating buttons with an eye tracker: “Yes”, “Mostly Yes”, “Mostly Not”, or “No”.

In the third epoch, “Speech Decoding”, T15 was shown the output of a speech decoder that was run on the neural data recorded during the first epoch. He was instructed to rate the decoded output by selecting one of four rating buttons with an eye tracker: “Correct”, “One Word Wrong”, “Mostly Correct”, or “Incorrect”.

The hypothetical scenarios were written by the researchers and were chosen to try to evoke self-generated speech about topics that T15 might use assistive technology to communicate about.

## 4.4 Neural language encoder

The neural language encoder (NLE) was a transformer (*53*) that mapped the neural activity recorded during a trial to a single neural language embedding. We trained it to match an LLM sentence embedding of the sentence T15 attempted to communicate (fig. S2A).

### Target embeddings

The target for each trial was the embedding of its sentence label when passed through Qwen3-Embedding-4B (*37*), which produced a 2,560-dimensional vector normalized to unit length. The embedding model was kept frozen and received only the sentence, with no instruction prompt. Many labels lacked capitalization or punctuation, so we first restored both using an LLM (Qwen3-8B) (*54*).

### Architecture

The NLE took as input a time series of 512-dimensional neural feature vectors recorded during a trial (threshold crossings and spike-band power from each of the 256 electrodes, in 20 ms bins). A patch embedding network then downsampled the neural data from 20 ms to 200 ms resolution (fig. S2C). It concatenated 10 consecutive time bins, projected the result to the model’s hidden dimension (512) via a learned linear layer, and stepped forward by 10 time bins, repeating across the input. Patch embedding reduced the compute required to process the neural data.

After downsampling, the neural data was processed by a series of 16 transformer blocks. Each block consisted of a multi-head self-attention sublayer (16 heads) followed by a position-wise feed-forward network (FFN), each wrapped in a residual connection. The FFN was a gated linear unit with a SiLU activation (*55*): its input was projected up to twice the FFN hidden dimension (1,536) and split into a value and a gate, the value was scaled element-wise by the SiLU-activated gate, and the result was projected back to the model’s hidden dimension. These blocks iteratively encoded the input neural data into contextualized latent representations. We used rotary positional embeddings (*56*) for positional encodings and RMSNorm (*57*) for normalizing activations before the self-attention and FFN sublayers. The NLE was bidirectional: we applied only a padding mask during self-attention, so each time step could attend to any other time step in the trial (a causal implementation variant is described later).

The outputs of the final block were normalized with RMSNorm, giving one contextualized representation for each 200 ms time step. Finally, we took the element-wise mean of these representations over the trial’s time steps, linearly projected the result to 2,560 dimensions, and normalized it to unit length, giving one neural language embedding per trial regardless of the trial’s length. The NLE had 58.5 million trainable parameters.

### Training objective

We trained the NLE to minimize the cosine distance between each trial’s neural language embedding and its target embedding:

$$L = 1 - \frac{e_{NLE} \cdot e_{LLM}}{\|e_{NLE}\| \|e_{LLM}\|}$$

where $e_{\text{NLE}}$ is the neural language embedding and $e_{\text{LLM}}$ is the LLM sentence embedding of the trial’s sentence label. The loss was averaged over the trials in a batch. LLM sentence embeddings encode surface, lexical, syntactic, and semantic properties of a sentence (*58*), so this objective encouraged the NLE to extract and encode any linguistic features that are both present in the neural activity and represented in the LLM embedding.

### Regularization

During training we applied stochastic depth (*59*), which randomly skips entire transformer blocks. The probability of skipping a block increased linearly with depth: block $n$ of $N$ was skipped with probability $p_{\text{n}} = p_{\text{max}} \cdot n/N$, where $p_{\text{max}} = 0.15$ and $N = 16$. This reflected the intuition that earlier blocks extract low-level features that later blocks depend on, and should therefore be skipped less often. All blocks were active during validation and inference. We additionally applied dropout to the outputs of the self-attention (0.1) and FFN (0.2) sublayers and to the attention scores (0.05).

### Data augmentation

We applied data augmentation during training to improve the model’s robustness to the variability inherent in neural data and to effectively increase the amount of available training data. Augmentations were applied on-the-fly to each training batch before it was passed to the NLE, and were not applied during validation or inference. We used time-warping, time-masking, and channel-masking, inspired by SpecAugment (*60*); additive noise, as in previous speech neuroprosthesis studies (*8*, *10*); random linear transformations; and mixup (*61*).

Time-warping locally stretched and compressed each trial along the time axis. Each trial was divided into contiguous segments by 1 to 5 evenly spaced control points (the number was chosen at random), and each segment was independently stretched or compressed by a factor drawn from a Gaussian centered at 1 (standard deviation 0.1, clamped to the range [0.5, 2.0]). The neural data was then resampled onto the resulting non-uniformly warped time axis by interpolation, which also changed the overall length of the trial.

Time-masking replaced 200 ms spans of contiguous time bins, overwriting each time bin with an instance of a learned mask vector. For each batch, we sampled one masking fraction (between 0.3 and 0.6), held fixed across that batch’s trials. Then, independently for each trial, we placed enough spans at random start positions to cover the sampled fraction of the trial. Because spans could overlap, the realized masked fraction only approximated the sampled fraction.

Channel-masking zeroed out both features (threshold crossings and spike-band power) of a random subset of electrodes for the entire duration of a trial. For each batch, we sampled a masking probability (between 0 and 0.3), and then independently zeroed each electrode in each trial with that probability.

We added independent, zero-mean Gaussian white noise (standard deviation 0.5) to every feature at every time bin, and a constant offset to each feature, drawn once per trial from a zero-mean Gaussian (standard deviation 0.2). We also multiplied each trial’s features by a random matrix equal to the identity matrix plus zero-mean Gaussian noise (standard deviation 0.025), which slightly changed the gain of each feature and mixed features with one another.

Mixup (*61*) trains a model on weighted averages of pairs of training examples, which encourages it to behave smoothly between them and reduces overfitting. We applied mixup to each training batch with probability 0.5. Each trial $i$ in the batch was paired with another trial $j$ chosen at random from the same batch, and both their neural data $x$ and their target embeddings $e$ were combined:

$$\tilde{x} = \lambda x_i + (1 - \lambda) x_j$$

$$\tilde{e} = \frac{\lambda e_i + (1 - \lambda) e_j}{\|\lambda e_i + (1 - \lambda) e_j\|}$$

where the weight $\lambda$ was drawn once per batch from a Beta(0.4, 0.4) distribution, so most mixed trials were dominated by one of the two. The mixed target was renormalized to unit length, and the shorter trial was zero-padded to the length of the longer one. Mixup was applied after time-warping and before all other augmentations.

### Training details

Linear-layer weights were initialized from a normal distribution with standard deviation $1/\sqrt{(\text{fan-in})}$. Following standard practice for deep residual transformers, the two residual output projections in each block (the attention output projection and the FFN down-projection) were additionally scaled by $1/\sqrt{(2N)}$, where $N$ is the number of transformer blocks, to prevent the variance of the residual stream from growing with depth (*62*).

We trained with mini-batch gradient descent. Each batch contained 128 trials drawn at random, with replacement, from all training trials. All sequences were zero-padded within a batch to the length of the longest sequence. After a batch was sampled, the neural data was augmented (as described above) and temporally smoothed with a Gaussian filter ($\sigma = 40$ ms); Gaussian smoothing was applied during both training and inference.

We optimized the model using the AdamW (*63*) and Muon (*64*) optimizers. All two-dimensional weight matrices were optimized with Muon, with the sole exception of the final projection to the embedding dimension; that projection, together with all remaining one-dimensional parameters, was optimized with AdamW. Weight decay was applied to the weight matrices (0.1 for Muon, 0.01 for AdamW) but withheld from biases, RMSNorm parameters, and the learned mask token. The learning rate followed a cosine decay schedule with a 2,000-step linear warmup, decaying from $5 \times 10^{-5}$ to $1 \times 10^{-5}$ for AdamW and from $1.5 \times 10^{-4}$ to $3 \times 10^{-5}$ for Muon. Before each optimizer step, the global norm of the gradients was clipped to a maximum of 10. Training was performed in automatic mixed precision using bfloat16, and was implemented in PyTorch (*65*).

We trained for 400,000 steps. Throughout training we maintained an exponential moving average of the model weights (decay 0.999), which reduces the effect of fluctuations in the weights late in training, and used the averaged weights for validation and inference.

### Cross-validation

To evaluate every trial with an NLE that had not been trained on it, we trained five NLEs using five-fold cross-validation, with trials randomly assigned to folds. Each NLE was trained on four folds (approximately 247,000 trials) and evaluated on the fifth. T15 sometimes attempted the same sentence more than once, so a held-out trial’s sentence could still appear in the training data. For analyses of held-out sentences, we therefore included only trials whose sentence label, ignoring capitalization and punctuation, was absent from the training data of the NLE that evaluated it. Pseudo-labeled trials were used for training but not for evaluation.

### Chance NLEs

To estimate chance performance, we trained an NLE on each of the same five folds, but shuffled the target embeddings among the trials in each training batch so that the neural data carried no information about its target. Chance NLEs were otherwise trained in the same way.

### Causal NLE

To measure how decodable information changes over the course of a trial (Fig. 2C), we trained a causal NLE. It was configured like the previously described NLE, except that we applied a causal mask during self-attention, so that no time step could attend to any later time step, and downsampled the neural data to 160 ms resolution. Rather than averaging over the entire trial, the causal NLE output an embedding at every time step, computed as the average of the model’s outputs up to that point. The loss was the cosine distance between this running average and the target embedding, averaged over all time steps, so the model learned to predict the full-sentence embedding from however much of the trial had been observed. Mixup augmentation was not used when training the causal NLE.

## 4.5 Neural semantic decoder

The neural semantic decoder (NSD) generated text from a neural language embedding (fig. S2B). Its architecture was based on language model variational autoencoders (LM-VAEs), which pair an encoder that maps a sentence to a distribution over a latent variable with a language model decoder that generates a sentence from that latent variable (*42*, *66*). Recent LM-VAEs build both parts from pretrained language models (*43*, *67*, *68*): the encoder maps a sentence to an LLM sentence embedding, and this embedding conditions an autoregressive LLM decoder as it generates text. Because the NLE outputs embeddings that closely align with LLM sentence embeddings, this architecture provides a natural framework for decoding neural language embeddings into text. We first pretrained an LM-VAE whose encoder was the same LLM sentence embedder that provided the NLE’s training targets (Qwen3-Embedding-4B) and then replaced this encoder with the NLE, creating an end-to-end decoder from neural activity to text.

### Architecture

The NSD had three parts: an encoder, a trainable adapter, and an LLM decoder (fig. S2B). The encoder mapped its input to a 2,560-dimensional embedding $e$. During pretraining, the encoder was an LLM sentence embedder and its input was a sentence. When decoding neural activity, the encoder was the NLE and its input was the neural data recorded during a trial. The decoder was Qwen3-1.7B (*54*). Encoder and decoder weights were kept frozen, and only the adapter between them was trained. The adapter had two modules, a latent head and a key-value (KV) projection. The latent head was a two-layer feed-forward network with a SiLU activation and a hidden dimension of 2,560. It mapped $e$ to the mean $\mu$ and log-variance of a diagonal Gaussian distribution over a 2,560-dimensional latent variable $z$. During training, $z$ was sampled from this distribution using the reparameterization trick (*66*):

$$z = \mu + \sigma \odot \varepsilon, \quad \varepsilon \sim N(0, I)$$

The KV projection conditioned the decoder on $z$. It was a second two-layer feed-forward network with a SiLU activation and a hidden dimension of 2,560, and mapped $z$ to the keys and values of two “memory” positions in each of the decoder’s 28 transformer layers. These were placed at the start of the decoder’s key-value cache (*43*, *67*), so the decoder could attend to them when generating every token.

### Training objective

The NSD was trained to generate a target sentence $y$ from the encoder’s embedding $e$ of the input. The loss had three terms:

$$L = CE(\hat{y}, y) + \beta \cdot KL(q(z|e) \parallel p(z)) + \lambda \cdot RL$$

where CE is the cross-entropy between the decoder’s predicted tokens ($\hat{y}$) and the tokens of the target sentence ($y$), KL is the Kullback-Leibler divergence between the latent distribution $q(z|e)$ and a standard normal prior $p(z)$, RL is a reinforcement learning term described below, and $\beta$ and $\lambda$, set separately for each training stage (see below), weight the KL and RL terms. The first two terms make up the negative evidence lower bound of a variational autoencoder (*66*).

LM-VAEs are prone to posterior collapse, in which the decoder learns to ignore the latent variable and relies only on the preceding words (*42*). To prevent this, we used free bits (*69*), so that each latent dimension could carry up to 2.0 nats of information without penalty (its KL divergence was only penalized above this value; a nat is the unit of information based on the natural logarithm), and we replaced a random 40% of the decoder’s input tokens with a padding token, so that the decoder had to rely on $z$ to predict the next word (*42*).

The RL term rewarded the decoder for producing sentences that conveyed the meaning of the target and were well formed, rather than sentences that reproduced its exact words. For each input, we sampled eight sentences from the decoder with nucleus sampling (*70*) (temperature 0.9, top-$p$ 0.95). The reward for each sampled sentence combined two scores:

$$r = 0.7 \cdot cos(E(\hat{y}), E(y)) + 0.3 \cdot Q(\hat{y})$$

where $E$ is the LLM sentence embedder and $Q$ is a quality score from an LLM judge. The judge was a frozen Qwen3-8B (*54*), which was shown all eight sampled sentences for an input at once, without the target sentence, and scored each one on whether it was coherent, concise, and understandable on its own. As in group relative policy optimization (GRPO) (*71*), rewards were converted to advantages by subtracting the mean and dividing by the standard deviation of the rewards in each group of eight, and the RL term was the negative log-probability of each sampled sentence multiplied by its advantage. At the start of training, $\lambda$ was set so that the RL term contributed 25% of the combined gradient norm, and it was increased linearly from 0 to this value over the first 500 steps.

### Pretraining

We pretrained the NSD on over 8 million sentences from conversational datasets, including PersonaChat, DailyDialog, EmpatheticDialogues, Blended Skill Talk, and SODA (*72–76*);

OpenWebText (*77*); and Wikipedia. During pretraining, the encoder was the LLM sentence embedder Qwen3-Embedding-4B (*37*), and each sentence was both the input and the target. To reduce computation, pretraining had two stages, each of which used only some of the loss terms. Both stages used the AdamW optimizer (*63*) with a weight decay of 0.01. The first stage used only the cross-entropy and KL terms ($\lambda = 0$), and $\beta$ was annealed cyclically to further prevent posterior collapse (*78*): in every cycle of 300 steps, $\beta$ was held at 0 for the first half, increased linearly to 0.1 over the next quarter, and held at 0.1 for the final quarter. It used an effective batch size of 64 and a learning rate of $3 \times 10^{-4}$ with linear warmup and cosine decay, for up to three passes through the corpus. The second stage added the RL term without the LLM judge, so the reward was the cosine similarity alone, and fixed $\beta$ at 0.02. It ran for 5,000 steps with a batch size of 32, a fixed learning rate of $1 \times 10^{-4}$, and the global norm of the gradients clipped to a maximum of 1.

### Finetuning on neural data

After pretraining, we replaced the LLM sentence embedder with a trained NLE and finetuned the NSD on T15’s neural data. The inputs were the neural data of trials from the NLE’s training data, and the targets were the sentences T15 attempted to communicate. Finetuning used all three loss terms, with $\beta$ fixed at 0.02, and the same optimizer settings and number of steps as the second stage of pretraining.

### Inference

For each trial, the NSD generated 65 candidate sentences from the neural language embedding. One was generated by greedy decoding from the mean of the latent distribution ($z = \mu$). The other 64 were generated by nucleus sampling (temperature 0.8, top-$p$ 0.95) from latent variables close to the mean ($z = \mu + 0.2\varepsilon$, where $\varepsilon \sim N(0, I)$). Each candidate was embedded with Qwen3-Embedding-4B, and the candidate with the highest cosine similarity to the neural language embedding was used as the output.

### Closed-loop decoding

During the Scenario-prompted Task, the NLE and NSD ran in real time. The neural data recorded from the start of the go epoch to its end, when T15 selected the button indicating he was finished, was passed through the NLE, and the NSD decoded the resulting neural language embedding as described above. The decoded sentence was typically ready about 1 s after the go epoch ended.

## 4.6 Speech decoder

The speech decoders used in this study were brain-to-text models that decoded the words T15 attempted to say from neural activity (*10*, *13*, *14*). First, a neural network trained with connectionist temporal classification (CTC) (*79*) predicted phoneme probabilities from the neural activity every 80 ms. Second, a 5-gram language model searched for the word sequences that best matched these probabilities, and an LLM rescored the resulting candidate sentences to select the final output.

The sentence labels of independent-use trials, and the decoded sentences T15 rated in the Scenario-prompted Task, came from T15’s independent-use speech decoder, which was described in previous studies (*10*, *13*).

For analyses that required running a speech decoder offline (Fig. 2C, figs. S6 and S7), we used our previously described transformer-based speech decoder (*14*), which we chose because it is the highest-performing speech brain-to-text decoder we are aware of. It was trained on the same cross-validation training data as the NLE in each analysis and evaluated on the same held-out trials. For the time-course analysis (Fig. 2C, fig. S6), we used a causal version, so that its output at each time point depended only on the neural activity up to that point.

## 4.7 Analysis procedures

### 4.7.1 Sentence retrieval and held-out performance (Fig. 1B, fig. S3A)

We evaluated the NLEs on held-out sentences across two distinct sentence sets: 4,126 Switchboard Copy Task trials and 122,074 independent-use trials. For sentence retrieval, we compared each trial’s neural language embedding with the LLM sentence embeddings of all sentences in its set, and counted the trial as correct if its own sentence had the highest cosine similarity. Chance was $1/n$, where $n$ is the number of sentences in the set, and 95% confidence intervals were Wilson score intervals. For fig. S3A, we computed the cosine similarity between each trial’s neural language embedding and its target LLM sentence embedding, and compared it with that of the chance NLE for the same fold on the same trials using a two-sided paired Wilcoxon signed-rank test.

### 4.7.2 Linguistic feature encoding (Fig. 1C, figs. S3B and S3C)

We measured how much of the variance in neural language embeddings could be explained by four groups of sentence features computed from their corresponding sentence labels. Phonemic features (41-dimensional) described how a sentence sounded: the number of times each of the 39 English phonemes occurred (from the CMU Pronouncing Dictionary (*80*) through g2p_en (*81*), with stress removed) and the total numbers of phonemes and syllables. Lexical features described which words a sentence contained: the counts of each word lemma, including function words (spaCy) (*82*), over a vocabulary of 12,221 lemmas, weighted by term frequency–inverse document frequency and reduced to 2,000 dimensions with truncated singular value decomposition, which kept 91% of their variance. Syntactic features (106-dimensional) described how a sentence was built: the counts of 26 part-of-speech tags, 45 dependency relations, and 25 phrase types; the maximum and mean depth of its phrase-structure and dependency trees, dependency length, and number of open nodes (*83*); and its numbers of clauses and embedded clauses (parsed with spaCy and Stanza (*84*)). Semantic features (705-dimensional) described what a sentence meant: following QA-Emb (*85*), they were the answers to yes/no questions such as “Does the sentence describe a physical action?” or “Does the sentence express a sense of urgency?” Of these questions, 674 came from QA-Emb, 56 of them reworded to refer to a conversation rather than a story, and 31 additional questions about care and communication were added. Each question was answered by two LLMs, Gemma 4 E4B (*86*) and Ministral 3 8B (*87*), each with two prompts (with and without five worked examples), and the feature was the fraction of the four answers that were yes.

We used 50,000 held-out sentence trials and predicted their neural language embeddings from the features with banded ridge regression, which fits a separate regularization strength to each feature group (*88*). Regularization was chosen by cross-validation within the training data, and performance was measured with five-fold cross-validation across sentences. Variance explained was $R^2$ over all held-out sentences and embedding dimensions. We fit a model for each feature group alone and for every combination of groups, and defined a group’s unique variance as the $R^2$ of the full model minus that of the model without that group. We repeated the analysis with the LLM sentence embeddings of the same sentences (figs. S3B and S3C).

### 4.7.3 Sentence clustering (Fig. 1D)

We chose six categories of semantically related sentences by k-means clustering of the LLM sentence embeddings of confirmed independent-use sentences, followed by merging and curating clusters by hand. Each category had 30 sentences ($n = 180$; examples in table S2). Each sentence’s neural embedding was computed by an NLE that held out all occurrences of that sentence during training. We plotted the first two principal components of the neural and LLM embeddings, computed separately for each. We classified each sentence with a leave-one-out nearest-centroid classifier, which assigned it to the category whose mean embedding, excluding the sentence itself, had the highest cosine similarity to it. Chance was the mean accuracy over 1,000 permutations of the category labels, and the one-sided p-value was the fraction of the 1,001 labelings (the observed one and the 1,000 permutations) whose accuracy was at least as high as the observed accuracy. For representational similarity analysis (RSA), we computed the Spearman correlation between the pairwise cosine distances of the neural and LLM embeddings.

### 4.7.4 Held-out word embeddings (Fig. 2A)

We used trials in which T15 attempted a single word in isolation (i.e., a one-word utterance). We clustered words with at least three such trials by their embeddings and defined categories by hand. The figure shows 54 words in six categories, where each word was attempted to be spoken during at least four single-word trials (2,076 trials total). We trained six NLEs, each without any trials containing one of its held-out words (14 to 16 per NLE) or a related word (one sharing its root, such as “love”, “loving”, or “loved” for “lovely”, or a similar phoneme sequence, such as “write”, “overwrite”, or “trite” for “right”; found automatically and checked manually by the authors), so that each word was embedded by an NLE never trained on it. Each word’s neural embedding was the normalized mean of its trials’ neural language embeddings, and its LLM embedding was the Qwen3-Embedding-4B embedding of the word alone. PCA, leave-one-out classification, chance, p-values, and RSA were computed as for sentence clustering.

### 4.7.5 Homophones (Fig. 2B)

Within the many sentences produced by T15, we identified 19 homophone pairs whose words each occurred more than 30 times in the dataset. To locate each occurrence, we used trials whose phonemes were decoded without error by a speech decoder and aligned the phoneme sequence to the neural data. We took the neural data from 1 s before each word’s first phoneme to 0.5 s after its last phoneme, and embedded it with a cross-validated NLE that was not trained on that trial. Within each pair, we subsampled the more frequent homophone word to match the other homophone in number of occurrences and in recording dates.

For the isolated words variant of this analysis, we embedded the go epoch of each Homophone Repetition Task trial (10 pairs, 158 trials).

Each word’s neural embedding was the normalized mean over its occurrences. For a pair $(a, b)$, $\Delta$ cosine similarity was the mean of $\cos(n_a, e_a) - \cos(n_b, e_a)$ and $\cos(n_b, e_b) - \cos(n_a, e_b)$, where $n$ and $e$ are the neural and LLM embeddings of each word, and we report mean $\Delta$ cosine similarity over pairs. We tested it with a one-sided permutation test that shuffled the word labels within each homophone pair across the data 10,000 times; the p-value was the fraction of the 10,001 labelings (the observed one and the 10,000 shuffles) whose mean $\Delta$ cosine similarity was at least as large as the observed one.

### 4.7.6 Temporal dynamics of decoding accuracy (Fig. 2C, fig. S6)

We trained a causal NLE and a causal speech decoder on the same training data and evaluated both on the same 20,693 held-out trials whose label was a single sentence of 3 to 20 words. Every 160 ms through each trial, we ran both models on the neural data recorded up to that point. For the NLE, we computed the cosine similarity between its output and the trial’s target embedding, minus chance, the mean similarity to the other trials’ targets. For the speech decoder, we computed $1 - \text{WER}$ between its output and the full sentence, where the word error rate (WER) is the number of word substitutions, deletions, and insertions needed to turn the output into the sentence, divided by the number of words in the sentence, so that words not yet decoded counted as errors. In fig. S6, we also embedded the speech decoder’s output with the LLM sentence embedder and scored it like the NLE’s output.

Each measure was divided by its mean over all trials’ accuracies when the decoder had access to data up to the end of each trial, so that 1 corresponds to full-trial performance. Each trial’s values were interpolated onto a grid of 1% steps of trial duration and averaged across trials (mean ± SEM). The slope curves are the derivative of the mean curve, smoothed with a Gaussian kernel ($\sigma$ = 4% of the trial).

### 4.7.7 Evaluating NSD outputs (Fig. 3B, fig. S8)

We analyzed 45 closed-loop trials. On 33 of them, T15 rated the speech decoder’s output as correct, and we used that output as the sentence he attempted to communicate. On these trials, we compared the NSD output with that sentence using BERTScore F1 (*44*) (RoBERTa-large, rescaled with baseline) and, in fig. S8, BLEURT-20 (*89*), the cosine similarity of their Qwen3-Embedding-4B and MPNet (paraphrase-mpnet-base-v2) (*90*) sentence embeddings, sentence BLEU (*91*), and WER. For each metric, chance was the mean score after shuffling the attempted sentences across the 33 trials 10,000 times, and the one-sided p-value was the fraction of the 10,001 assignments (the observed one and the 10,000 shuffles) whose mean score was at least as good as the observed mean. We tested the agreement between each metric and T15’s meaning ratings (Yes = 4 to No = 1) with a two-sided test of Kendall’s $\tau_b$.

### 4.7.8 Dataset topics (figs. S1B and S1C)

We embedded each unique independent-use sentence with Qwen3-Embedding-4B, using an instruction to represent the sentence’s topic, reduced the embeddings to 128 dimensions with PCA, and clustered them with k-means ($k = 40$). We named the clusters by hand from example sentences and grouped them into seven topics (examples in table S1). Each trial took the topic of its sentence, and Copy Task trials formed their own category.

### 4.7.9 Training data scaling (fig. S4)

We held out the 29 most recent independent-use sessions included in this study, and split each session’s trials into test (50%), validation (10%), and training (40%) sets. We built nested training sets of 2,000 to 250,000 trials from these training trials plus trials from earlier sessions, added most recent first. We then trained one NLE and one chance NLE on each training set, with fewer steps and smaller NLEs for smaller training sets. We evaluated them on the 1,748 test trials whose sentence label did not appear in any training set. Because T15 occasionally repeated a test sentence verbatim, these trials contained 1,738 unique sentences; sentence retrieval used only the earliest trial of each sentence (1,738 trials), with all 1,738 sentences as candidates, and BERTScore F1 compared the top-1 retrieved sentence with the attempted sentence. Confidence intervals were Wilson score intervals for retrieval and percentile bootstrap intervals (10,000 resamples of trials) otherwise.

### 4.7.10 Contribution of each array (fig. S5)

We trained NLEs on neural activity from each array alone and on neural activity from all but one array, and evaluated on 18,346 held-out trials. We report the mean cosine similarity between neural language embeddings and target embeddings on the held-out trials, with 95% percentile bootstrap confidence intervals (10,000 resamples of trials), and chance from an NLE trained on activity from all arrays with shuffled targets.

### 4.7.11 Combining the NLE with a speech decoder (fig. S7)

The aim of this analysis was to improve a state-of-the-art speech decoder’s performance (i.e., lower its WER) by adding the linguistic information in neural language embeddings to the decoder’s predictions, so that more accurate sentences were chosen from the candidates the speech decoder proposed for each trial. We tested two methods: rescoring the candidates with the trial’s neural language embedding, and rescoring them with a neural language embedding to which a learned transformation had been applied to make it more useful for this rescoring.

We trained an NLE and a bidirectional speech decoder (*14*) on the same training dataset and then evaluated both on the same 41,316 held-out trials. For each trial, the speech decoder’s predicted phoneme probabilities were decoded by beam search with a 5-gram language model into the 100 most likely sentences, which an LLM then rescored. Each candidate received a speech decoder score, which was the sum of its log-probabilities under the phoneme model, the 5-gram model (weighted 1.5), and the LLM (weighted 0.45). Candidates and true sentence labels were standardized by lowercasing, removing punctuation, using American spellings, and expanding contractions. Duplicate candidates were merged, leaving up to 100 candidates per trial (median 87). We excluded 64 trials with only a single candidate and 2,330 trials whose label was spelled out letter by letter, leaving 38,922 trials.

First, for each candidate $i$, we combined its speech decoder score with the cosine similarity between its LLM sentence embedding and the trial’s neural language embedding: $S_i = s_i + \lambda \cos(x, c_i)$, where $s_i$ is the candidate’s speech decoder score, $x$ the neural language embedding, $c_i$ the candidate’s LLM sentence embedding (Qwen3-Embedding-4B, from the standardized text), and $\lambda$ sets how much the neural language embedding counts relative to the speech decoder score. The decoder output was the candidate with the highest combined score, so a candidate that the speech decoder scored lower could be chosen if its meaning was closer to the neural language embedding.

We chose $\lambda$ by cross-validation across research sessions, each recorded on a different day. We divided the sessions at random into ten groups. For each group, 10% of the other nine groups’ sessions were set aside as validation sessions, $\lambda$ was chosen from a grid (0 and 16 values spaced logarithmically from 1 to 1,000) as the value giving the fewest total word errors on these validation sessions, and the group’s trials were decoded with that $\lambda$ (median 25.1 across groups), so that no trial was decoded with a $\lambda$ chosen using its own session.

Second, we adapted the neural language embeddings to be better suited to this rescoring. Our motivation for this was recognizing that the NLE was trained to match the LLM sentence embedding of the attempted sentence, not to pick out the correct sentence from candidates that often differ from it by a single word and so have nearly identical LLM sentence embeddings. We therefore learned a linear projection of the neural language embedding, $q = x + Wx$, that made the correct candidate more likely to be chosen. $W$ was a 2,560 × 2,560 matrix initialized to zero, so that each adapted neural language embedding $q$ started out equal to the original $x$.

To train $W$, the cosine similarities between $q$ and a trial’s candidates were converted into probabilities, $p_i = \frac{exp(\tau \, cos(q, c_i))}{\Sigma_j \, exp(\tau \, cos(q, c_j))}$, where $\tau$ was a learned temperature. The loss was the cross-entropy between these probabilities and a target that put all probability on the candidate with the fewest word errors (shared equally among ties), so that training moved $q$ toward the most accurate candidate and away from the others. $W$ and $\tau$ were trained with the same cross-validation: for each group, on the other nine groups’ sessions except the validation sessions, with Adam (learning rates of $1 \times 10^{-5}$ for $W$ and $1 \times 10^{-2}$ for $\tau$; batch size 256) until the loss on the validation sessions had not improved for 1,000 steps, for at most 20,000 steps. The second method’s combined score was then $S_i = s_i + \lambda \, cos(q, c_i)$, with $\lambda$ chosen for each group in the same way as for the first method (median 158.5 across groups).

WER was computed over all trials together: the total number of word errors divided by the total number of words in the true sentence labels. We computed 95% percentile confidence intervals for each decoder’s WER, and for the relative change in WER between decoders, from 10,000 paired bootstrap resamples of trials (the same resamples for all decoders). We compared each pair of decoders with a two-sided paired permutation test that randomly swapped the two decoders’ word errors on each trial, 10,000 times; the p-value was the fraction of the 10,001 assignments (the observed one and the 10,000 permutations) whose difference in total word errors was at least as large in magnitude as the observed difference.

## 4.8 Compute resources

**Offline analyses**: Offline analyses and model training were conducted on six machines running Ubuntu 22.04 LTS, each with one or two GPUs (Nvidia RTX 4090s, RTX 5090s, or RTX PRO 6000 Blackwells). Each computer had between 128 GB and 512 GB of system memory.

**Closed-loop research sessions**: The real-time speech and language decoders were implemented using a local computer setup that contained ample GPU, CPU, and memory resources to enable high-bandwidth neural recording and low-latency neural decoding. This local setup interfaced with the NeuroPlex E headstages to control neural recording, processed raw 30 kHz neural data, and extracted neural features. This setup was also responsible for CPU- and GPU-intensive operations including real-time decoder inference, phoneme-to-word language modeling, closed-loop decoder finetuning, and user-facing task display. All machines were connected via a local area network and synchronized using the Backend for Realtime Asynchronous Neural Decoding (BRAND) framework (*92*). Code was implemented in Python, C, and MATLAB.

# 5. Supplement

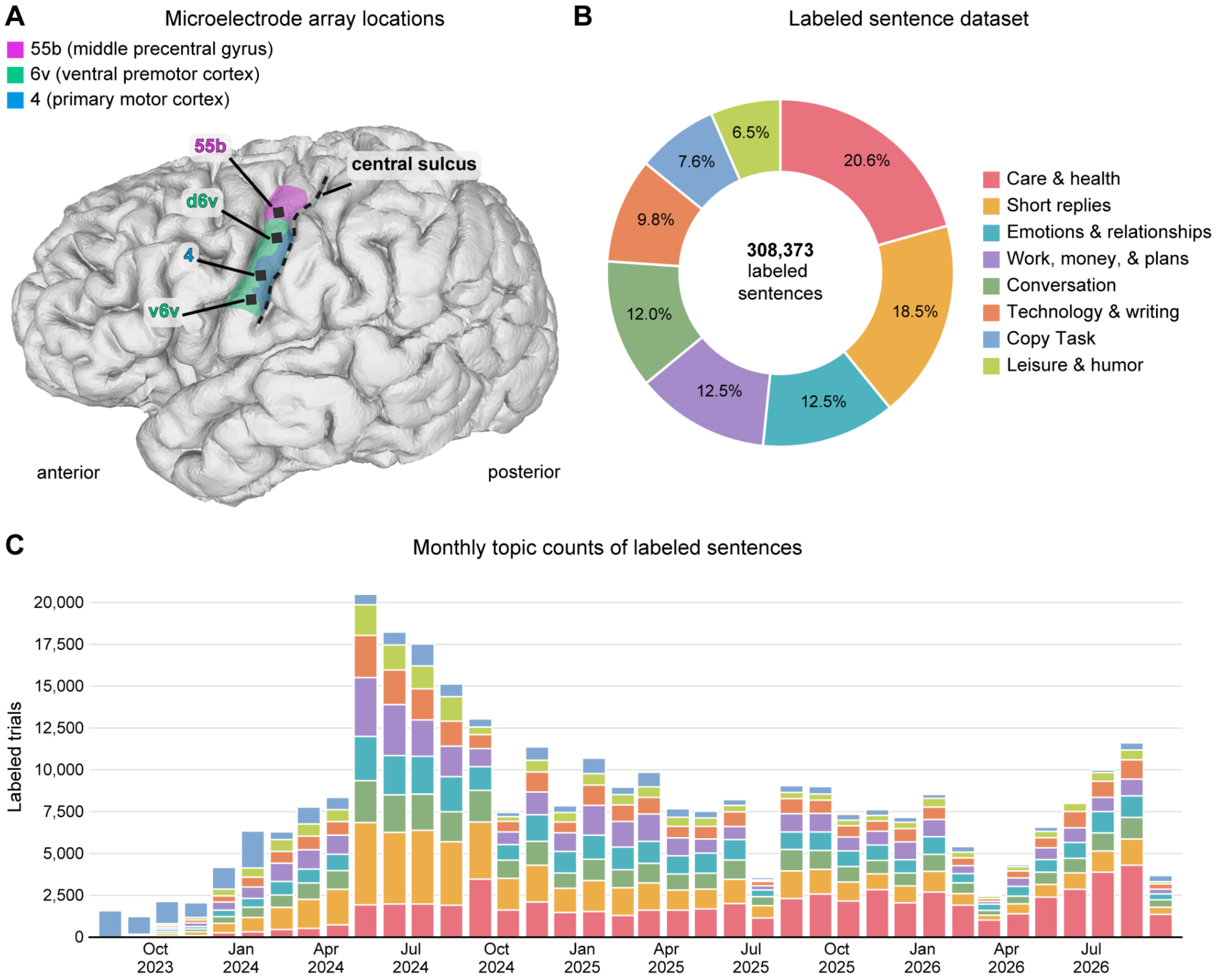

**Figure S1. Participant and dataset. A:** Participant T15's cortical structure was reconstructed from pre-surgical fMRI scan sequences. Estimates of relevant cortical areas (acquired through the Human Connectome Project pipelines) are overlaid on the brain. Black squares mark the four microelectrode arrays; dashed line, central sulcus. B: Topics of all 308,373 labeled trials from 872 sessions (August 2023 to September 2026), as a percentage of trials (216,537 labels confirmed by T15 and 91,836 pseudo-labeled offline). Independent-use sentences were assigned to seven topics by clustering their LLM sentence embeddings; Copy Task trials form their own category. C: Labeled trials per calendar month, colored by topic as in B.

**Table S1. Representative sample of dataset sentences**

| Category | Representative sentence examples |
|---|---|
| Care & health | Can you move my head down please. |
| | Can you look at my tidal volume on the breathing machine. |
| | Can you give me the medicine now. |
| | How much food do I have left? |
| Short replies | Yes I think so. |
| | I do not know. |
| | Okay that is great thank you. |
| | What was your question? |
| Emotions & relationships | Much love to you and your family. |
| | I love you so much. |
| | How is our daughter doing? |
| | Great to see you my friend. |
| Work, money, & plans | The executive summary will get specific about what we think are the priorities. |
| | Maybe we try to do a critical path analysis. |
| | What is the latest on the job front? |
| | And everything else is on auto ship |
| Conversation | Yes please if you can. |
| | I am ready when you are. |
| | Let's go ahead and do it. |
| | Does that make sense what I am saying? |
| Technology & writing | Can you move this to the other monitor? |
| | Can you reply to this message? |
| | Put a period after the word time. |
| | Sent from my brain. |
| Copy Task | The Dallas Cowboys are going to have a problem if their quarterback gets hurt. |
| | Their training isn't what we need in this country. |
| | I do it by myself in a group of maybe forty or so. |
| | Tim would like to take on other genres. |
| Leisure & humor | Have you watched this show? |
| | Play her the trailer for the movie. |
| | I am going to beat that joke into the ground. |
| | Hello darkness my old friend. |

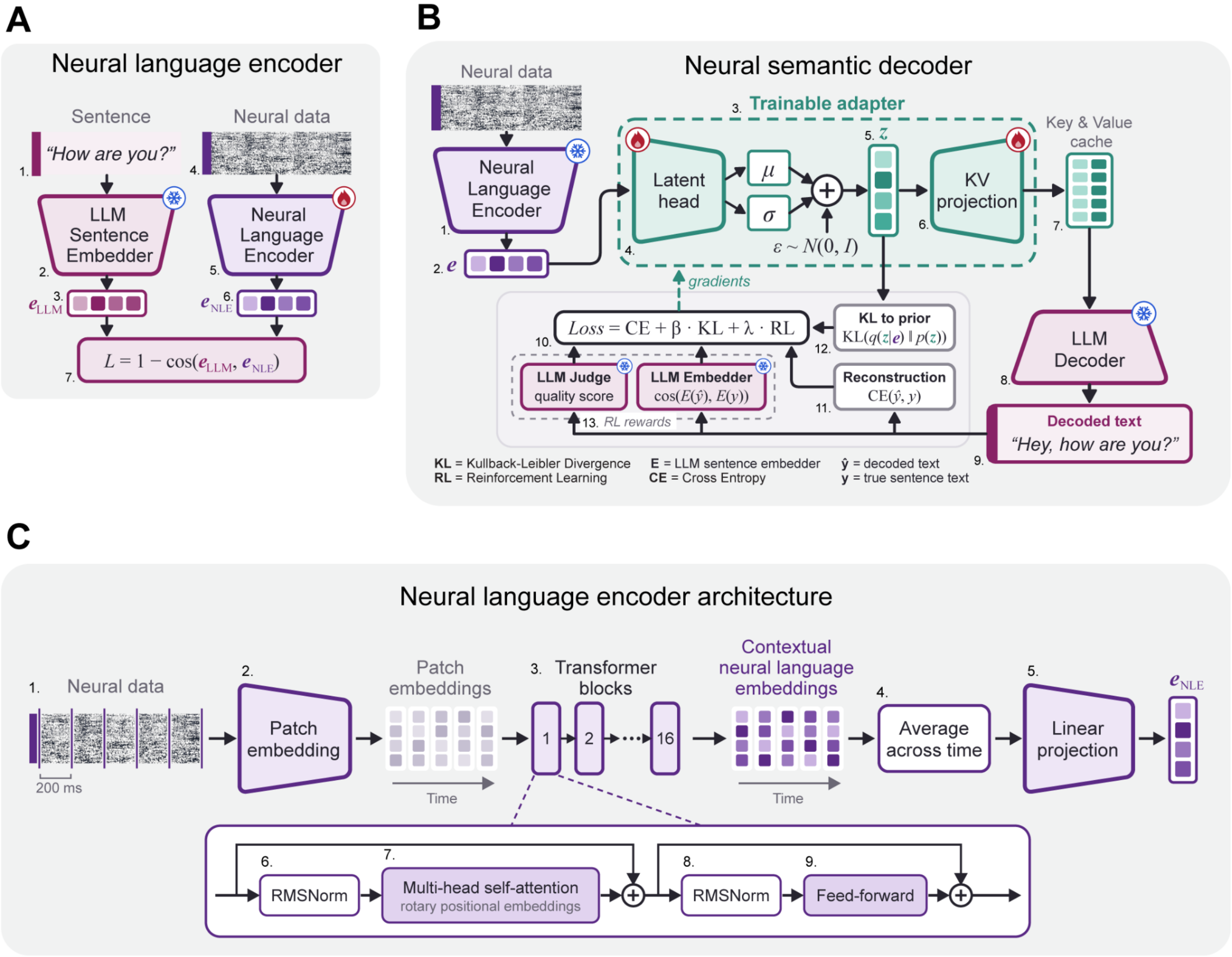

**Figure S2. Neural language encoder and neural semantic decoder architecture.** **A**: Training schematic for the neural language encoder (NLE). Given the sentence label for a trial (1), a frozen LLM sentence embedder (2) produces a target sentence embedding (3). From the corresponding trial neural data (4), the NLE (5) is trained to produce the same embedding (6) as the LLM via cosine similarity loss (7). **B**: Neural semantic decoder (NSD). The frozen NLE (1) maps neural data to a neural language embedding (2; e). A trainable adapter (3) maps e through a latent head (4) to a latent variable (5; z) and projects (6) z into the key and value cache (7) of a frozen LLM decoder (8; Qwen3-1.7B), which generates the decoded text (9; $\hat{y}$). During finetuning, the adapter is trained with a loss (10) that combines the cross-entropy (11; CE) between $\hat{y}$ and the attempted sentence (y), the Kullback-Leibler divergence (12; KL) between the latent distribution and its prior, and reinforcement learning (13; RL) rewards from a frozen LLM judge (Qwen3-8B) that scores the quality of $\hat{y}$ and from the cosine similarity between the LLM sentence embeddings (E) of $\hat{y}$ and y. **C**: Architecture of the NLE. Neural data (1) is divided into 200 ms patches, and each patch is mapped to a patch embedding (2). A stack of 16 transformer blocks (3; one block is expanded below) turns these into one contextual neural language embedding per time step. The contextual embeddings are averaged across time (4) and linearly projected (5) to give the neural language embedding (eNLE). Each transformer block applies RMSNorm (6) and multi-head self-attention with rotary positional embeddings (7), then RMSNorm (8) and a feed-forward network (9), each pair with a residual connection.

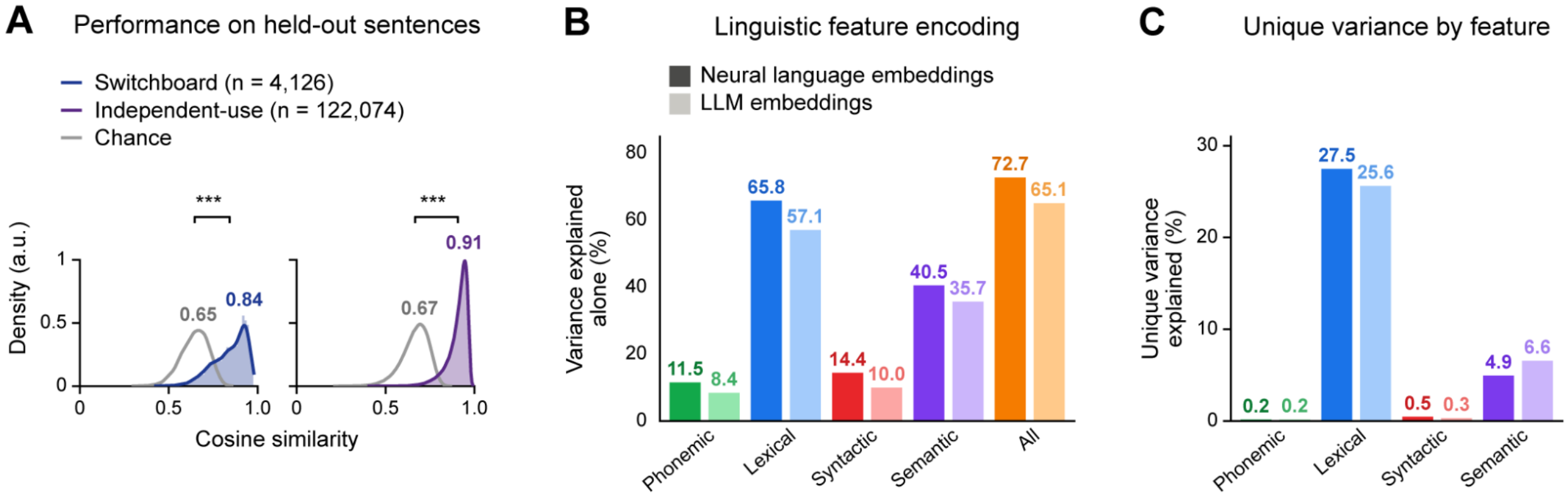

**Figure S3. NLE performance metrics. A:** Performance of the NLE on held-out Switchboard sentences (left; $n = 4,126$) and independent-use sentences (right; $n = 122,074$), measured as the cosine similarity between each trial’s predicted neural embedding and the target LLM embedding of its sentence. Chance distributions (gray) were obtained by applying an NLE trained on shuffled labels to the same trials. NLE and chance cosine similarities on the same trials were compared with a paired Wilcoxon signed-rank test (*** $p < 0.001$ for both sets). 96.70% of Switchboard trials and 99.59% of independent-use trials were above their respective chance means. **B:** Variance in neural language embeddings (darker shading) and in LLM sentence embeddings of the same sentences (lighter shading) explained by each linguistic feature group alone and by all four combined (cross-validated, $n = 50,000$ held-out sentences, one trial each). **C:** Variance explained uniquely by each feature group, beyond the other three.

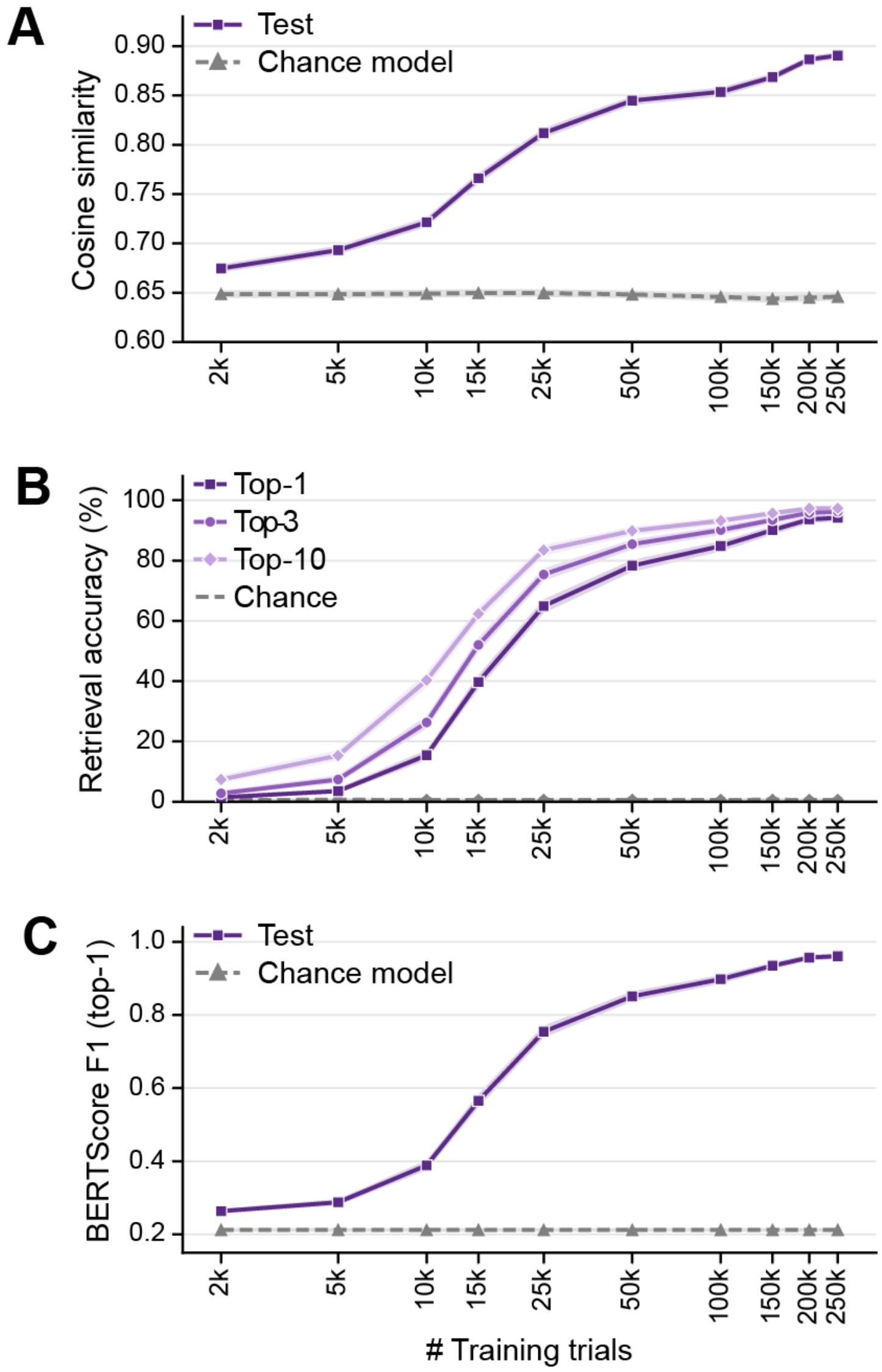

**Figure S4. Training data scaling.** NLEs were trained on 2,000 to 250,000 trials and evaluated on the same fixed test set of 1,748 held-out trials recorded over one month whose sentence labels were absent from training sets. The x-axis is log scale. **A**: Cosine similarity between neural embeddings and target LLM sentence embeddings. **B**: Top-1, top-3 and top-10 retrieval accuracy for identifying each trial's sentence among the 1,738 unique test sentences (one trial per sentence). **C**: BERTScore F1 between the top-1 retrieved sentence and the attempted sentence, on the same 1,738 trials. Points show the mean, shading shows 95% CIs, and gray dashed lines show chance (encoders trained with shuffled neural–target pairings at each training set size).

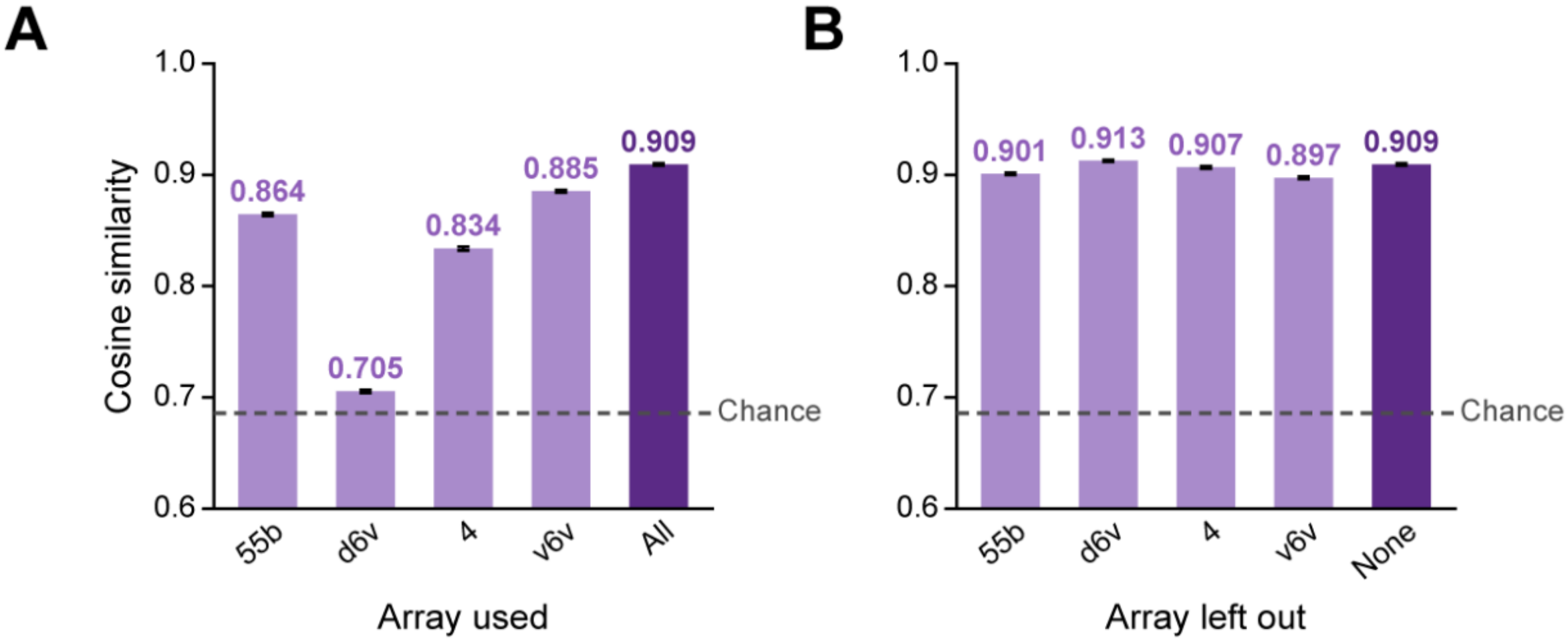

**Figure S5. Neural language encoding performance by array. A:** Cosine similarity between predicted and target sentence embeddings for NLEs trained and evaluated on a single array or on all four arrays. **B:** The same metric for NLEs trained on all arrays except the one indicated; None is the all-four-array encoder. Bars show the mean over 18,346 held-out trials, error bars show 95% bootstrap CIs, and the dashed line shows chance (an encoder trained with shuffled neural–target pairings).

**Table S2. Sentence clustering representative examples**

| Category | Representative sentence examples |
| --- | --- |
| Affection | Hello little one I love you very much. |
| | So beautiful and so many memories are coming back to me with this. Thank you so much. I am still basking in the glow of your visit. Love you. |
| | Snuggle up to you. |
| | Starting with the last one, I love you so much and I am so happy that you are here with me. |
| | Okay, see you soon And you are perfect. |
| | I love you and thank you for your support and hope you feel better very soon. |
| | I care about you and want you to be happy. |
| | My heart is with you. |
| Food, Drink, Mouth | A little more water in my mouth, please, and then go in my mouth. |
| | I am probably going to have to take off my mask to go in my mouth before you go home. But can you also get the m letter drink and put it in my feeding tube? And can you use the same amount as the day before? A little bit more than previously? |
| | Turn it off when I am not having it. Did you give me the food already? Then I am not having food? I am having water, and I want to continue that until it is done. My original question is, how much more do I have left? |
| | Give me. Give me so yummy in my tummy. |
| | I feel like I may need suction for the oral care. Can you have it ready, please? |
| | So I am going to try to be without it for the rest of the time and will need some regular oral action, but also water in my mouth, like right now. I will take you up on your offer. |
| | Can you go ahead and feed me? |
| | Time to brush my teeth and give me more food. |
| Refusal | I am going to sit this one out, but please continue to ask in the future. |
| | I want to avoid. |
| | I am not going to go over this again right now. |
| | I want it out of my face. |
| | I do not right now. |
| | Not over, please. |
| | And I will need to not do that. |
| | Please stop until I ask for something. |
| Agreement | Ready, yes, exactly. |
| | Positive. |
| | This makes sense. |
| | It is approved. |
| | Fully. |
| | Yes, that is right, my love. |
| | I would say that is correct. |
| | Something like that. Yes. |
| Care requests | I may have to call you in to move my head down. |
| | Can you help me out, please? |
| | When you are finished back there, can you move my head straight up and down? And center my mask on my face? Because there is a leak on the right side of my nose going into my right eye. |
| | Can you give me some slack in the line by moving the breathing tube over to my lap? Yes. |
| | Awesome, can you move me on the seat? A regular push and pull. |
| | Can you just move my hips? The rest of the way back left? It is only a little bit more. |
| | Turn it off and, okay, I may ask you to tilt me forward in the chair and hold my forehead. |
| | Can you help me get in a comfortable position? |
| Humor | Pulling your leg. |
| | I like to watch comedy. |
| | Very funny and very painful at the same time. |
| | I have not, I can imagine it is f***ing hilarious. [obscenity redacted for publication, but was spelled out in actual neuroprosthesis use] |
| | The reference to being a power user is supposed to be humorous. It is a joke. |
| | I was doing it in a different way. Evil laugh, just kidding my love. |
| | I am very committed to the joke. |
| | It's like a joke I heard once. |

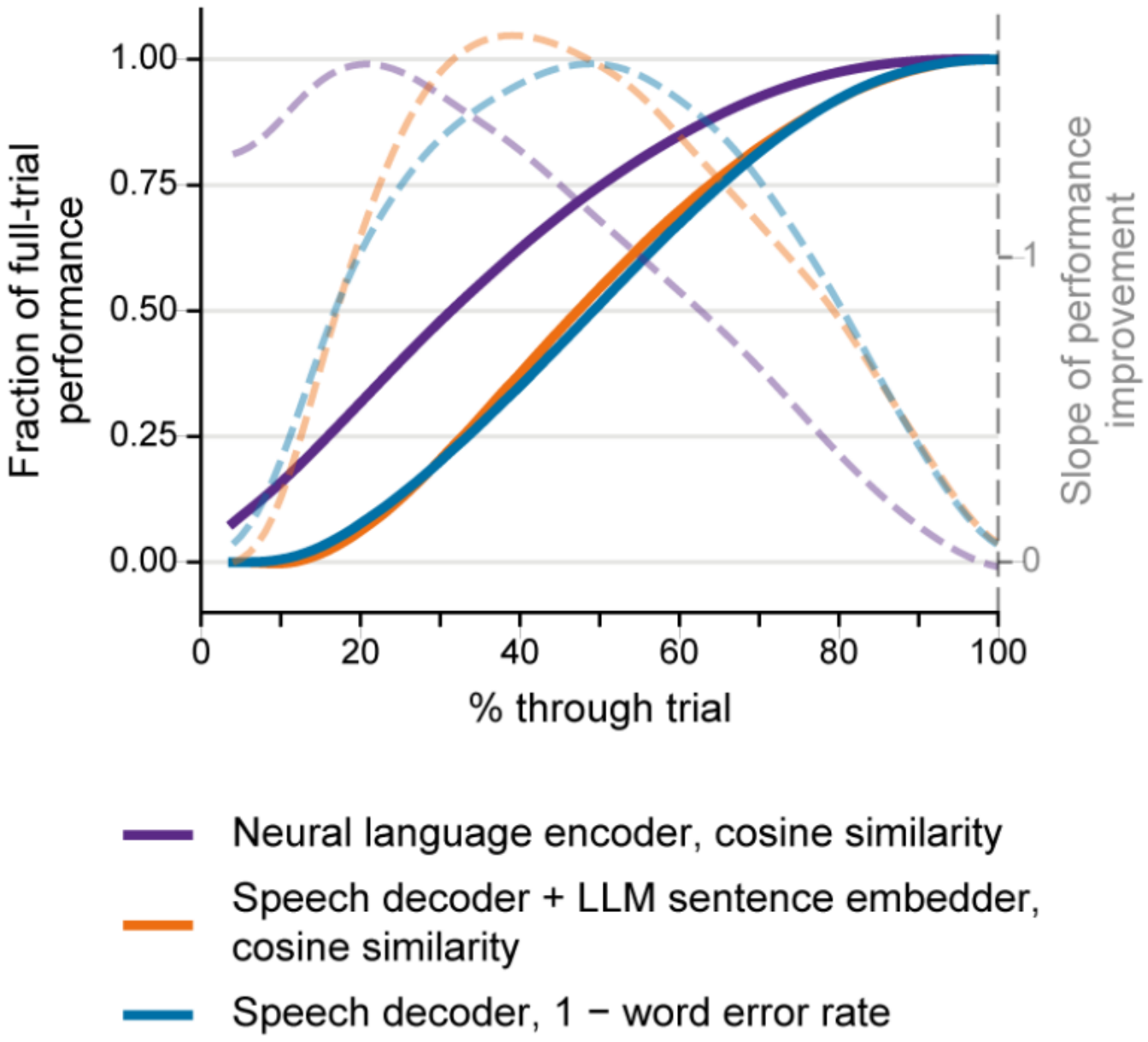

**Figure S6. Temporal dynamics of decodable linguistics.** Information available over the course of held-out trials (n = 20,693) from a causal NLE and speech decoder extended every 160 ms, as in Fig. 2C, with an additional measure of the speech decoder output: the cosine similarity between its LLM sentence embedding and the LLM embedding of the full sentence (orange), rescaled from chance (0) to full-trial performance (1) as for the NLE. Mean ± SEM.

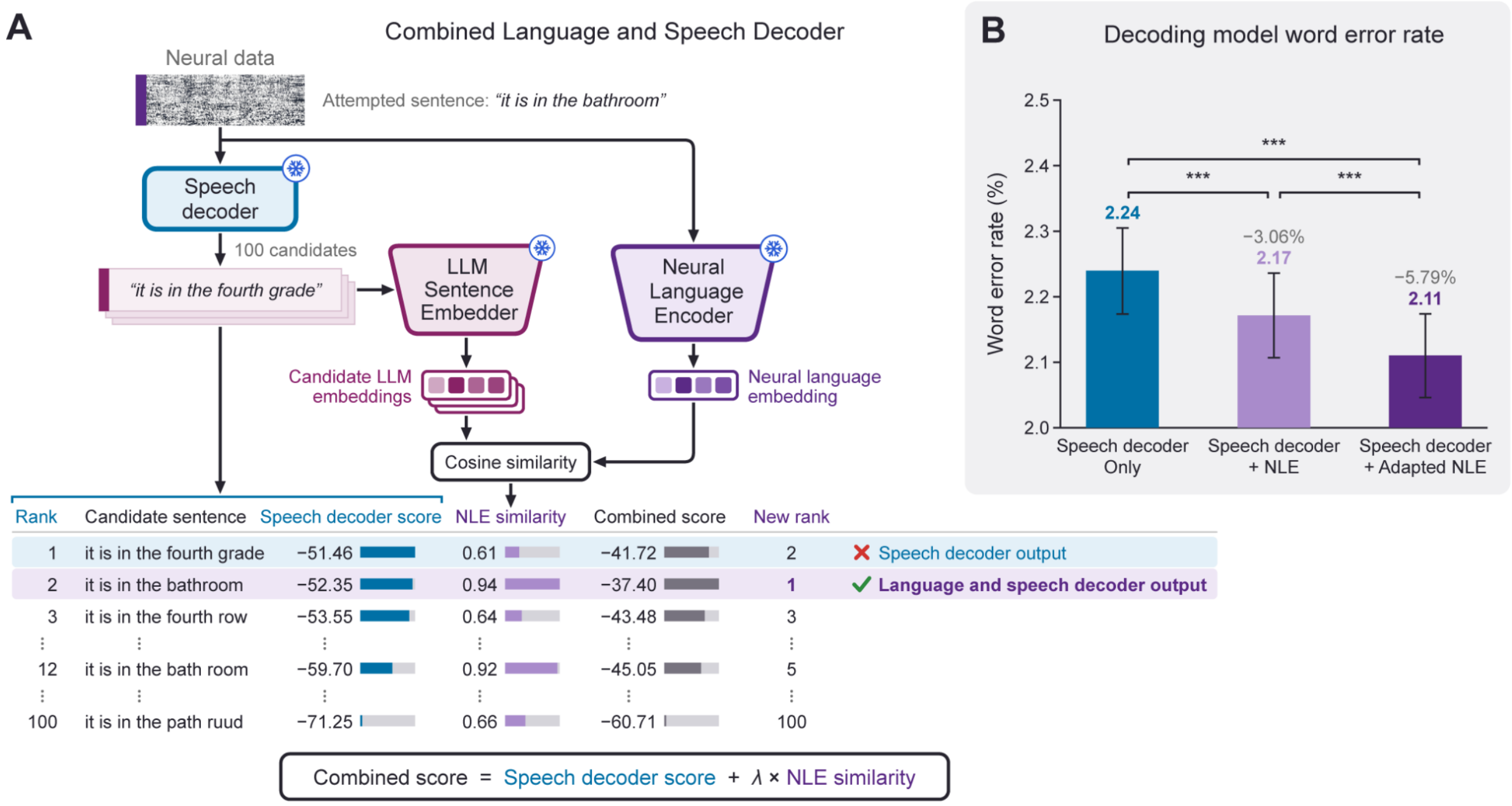

| Rank | Candidate sentence | Speech decoder score | NLE similarity | Combined score | New rank | |
|---|---|---|---|---|---|---|
| 1 | it is in the fourth grade | −51.46 | 0.61 | −41.72 | 2 | ✗ Speech decoder output |
| 2 | it is in the bathroom | −52.35 | 0.94 | −37.40 | **1** | ✓ **Language and speech decoder output** |
| 3 | it is in the fourth row | −53.55 | 0.64 | −43.48 | 3 | |
| ⋮ | ⋮ | ⋮ | ⋮ | ⋮ | ⋮ | |
| 12 | it is in the bath room | −59.70 | 0.92 | −45.05 | 5 | |
| ⋮ | ⋮ | ⋮ | ⋮ | ⋮ | ⋮ | |
| 100 | it is in the path ruud | −71.25 | 0.66 | −60.71 | 100 | |

**Figure S7. Improving speech decoding with neural language embeddings. A:** Schematic of a combined language and speech decoder, shown with a held-out sentence trial. From neural data, a speech decoder proposes 100 candidate sentences and an NLE forms a neural language embedding. Each candidate receives a speech decoder score and an NLE similarity, which is the cosine similarity between its LLM sentence embedding and the neural language embedding. A combined score adds NLE similarity, weighted by $\lambda$, to the speech decoder score, and forms a final rank ordering, choosing the highest scoring candidate as the decoded text. Horizontal table bars show each score within its range across the trial's 100 candidates. **B:** Word error rate of the speech decoder alone and combined with the NLE (shown in A) or an NLE whose embedding is first passed through a linear projection trained to emphasize what distinguishes competing candidates ("Adapted NLE"). Bars show word error rate over 38,922 held-out trials, error bars show 95% bootstrap CIs, and percentages show the relative change from speech decoder alone. Word errors of each pair of decoders on the same trials were compared with a paired permutation test (*** $p < 0.001$ for all three pairs).

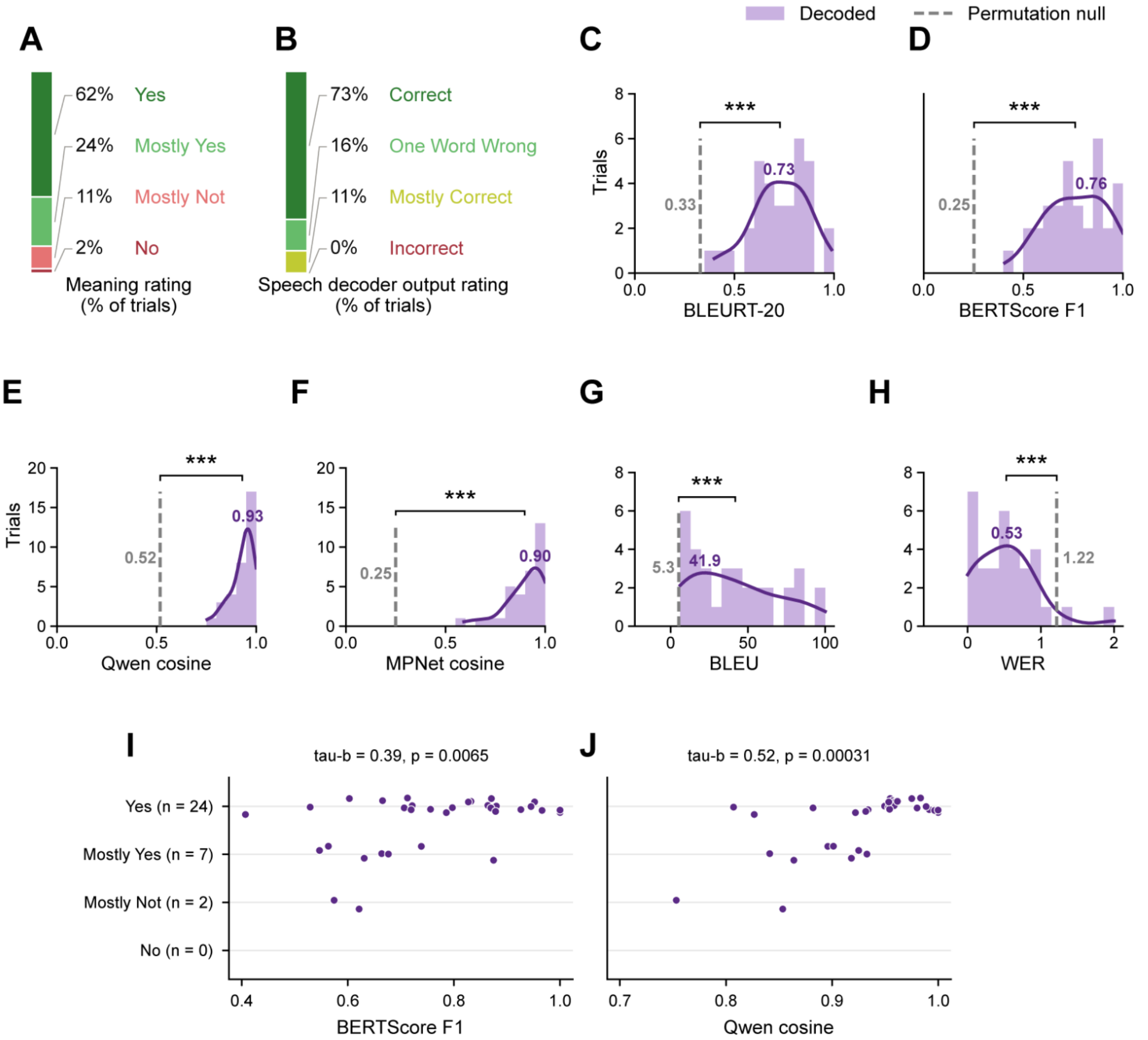

**Figure S8. Closed-loop semantic decoding metrics.** **A:** T15's ratings of whether the NSD output conveyed his intended meaning ($n = 45$ trials). **B:** T15's ratings of the speech decoder output on the same trials. **C–H:** Similarity between NSD outputs and ground-truth sentences on the 33 trials in which T15 rated the speech decoder output as correct, using that output as the ground truth. Each panel scores the same trials with a different metric: BLEURT-20 (C), a learned metric that predicts human ratings of how well a sentence matches a reference; BERTScore F1 (D), the similarity of the two sentences' contextual word embeddings; Qwen cosine (E) and MPNet cosine (F), the cosine similarity between Qwen3-Embedding-4B or MPNet sentence embeddings; BLEU (G), the overlap of word sequences (0–100); and word error rate (WER; H), where lower is better. Histograms show per-trial scores with a density curve; numbers report the mean. Dashed lines show the mean of a permutation null in which ground-truth sentences were shuffled across trials 10,000 times (*** $p < 0.001$, one-sided permutation test). **I, J:** BERTScore F1 (I) and Qwen cosine (J) of each trial from C–H, grouped by T15's meaning rating, with Kendall's $\tau b$ between score and rating.

# References

1. I. Papathanasiou, P. Coppens, *Aphasia and Related Neurogenic Communication Disorders* (Jones & Bartlett Learning, ed. 2, 2017; https://books.google.com/books?id=2J_OCwAAQBAJ).

2. GBD 2021 Stroke Risk Factor Collaborators, Global, regional, and national burden of stroke and its risk factors, 1990–2021: a systematic analysis for the Global Burden of Disease Study 2021. *Lancet Neurol.* **23**, 973–1003 (2024).

3. H. L. Flowers, S. A. Skoretz, F. L. Silver, E. Rochon, J. Fang, C. Flamand-Roze, R. Martino, Poststroke Aphasia Frequency, Recovery, and Outcomes: A Systematic Review and Meta-Analysis. *Arch. Phys. Med. Rehabil.* **97**, 2188-2201.e8 (2016).

4. A. Grönberg, I. Henriksson, A. G. Lindgren, Long-term prognosis and health-related quality of life for people with Aphasia in Sweden. *Aphasiology* **40**, 353–365 (2026).

5. J. Li, A. Singh, N. Tandon, Transitioning from speech to language brain–computer interfaces. *Nat. Rev. Bioeng.* **4**, 702–704 (2026).

6. A. B. Silva, K. T. Littlejohn, J. R. Liu, D. A. Moses, E. F. Chang, The speech neuroprosthesis. *Nat. Rev. Neurosci.* **25**, 473–492 (2024).

7. S. D. Stavisky, Restoring Speech Using Brain–Computer Interfaces. *Annu. Rev. Biomed. Eng.* **27**, 29–54 (2025).

8. F. R. Willett, E. M. Kunz, C. Fan, D. T. Avansino, G. H. Wilson, E. Y. Choi, F. Kamdar, M. F. Glasser, L. R. Hochberg, S. Druckmann, K. V. Shenoy, J. M. Henderson, A high-performance speech neuroprosthesis. *Nature* **620**, 1031–1036 (2023).

9. S. L. Metzger, K. T. Littlejohn, A. B. Silva, D. A. Moses, M. P. Seaton, R. Wang, M. E. Dougherty, J. R. Liu, P. Wu, M. A. Berger, I. Zhuravleva, A. Tu-Chan, K. Ganguly, G. K. Anumanchipalli, E. F. Chang, A high-performance neuroprosthesis for speech decoding and avatar control. *Nature* **620**, 1037–1046 (2023).

10. N. S. Card, M. Wairagkar, C. Iacobacci, X. Hou, T. Singer-Clark, F. R. Willett, E. M. Kunz, C. Fan, M. Vahdati Nia, D. R. Deo, A. Srinivasan, E. Y. Choi, M. F. Glasser, L. R. Hochberg, J. M. Henderson, K. Shahlaie, S. D. Stavisky, D. M. Brandman, An Accurate and Rapidly Calibrating Speech Neuroprosthesis. *N. Engl. J. Med.* **391**, 609–618 (2024).

11. M. Wairagkar, N. S. Card, T. Singer-Clark, X. Hou, C. Iacobacci, L. M. Miller, L. R. Hochberg, D. M. Brandman, S. D. Stavisky, An instantaneous voice-synthesis neuroprosthesis. *Nature* **644**, 145–152 (2025).

12. K. T. Littlejohn, C. J. Cho, J. R. Liu, A. B. Silva, B. Yu, V. R. Anderson, C. M. Kurtz-Miott, S. Brosler, A. P. Kashyap, I. P. Hallinan, A. Shah, A. Tu-Chan, K. Ganguly, D. A. Moses, E. F. Chang, G. K. Anumanchipalli, A streaming brain-to-voice neuroprosthesis to restore naturalistic communication. *Nat. Neurosci.* **28**, 902–912 (2025).

13. N. S. Card, T. Singer-Clark, H. Peracha, C. Iacobacci, X. Hou, M. Wairagkar, Z. Fogg, E. C. Offenberg, L. R. Hochberg, S. D. Stavisky, D. M. Brandman, Long-term independent use of an intracortical brain–computer interface for speech and cursor control. *Nat. Med.* **32**, 2504–2510 (2026).

14. Z. M. Fogg, N. S. Card, M. Wairagkar, A. Srinivasan, T. Singer-Clark, X. Hou, E. Okorokova, H. Peracha, C. Iacobacci, T. Brailow, J. Jude, H. Levi-Aharoni, T. Le, D. Mifsud, P. I. Deevi, S. R. Nason-Tomaszewski, A. L. Pritchard, Y. Zhang, B. Richards, P. Bechefsky, L. R. Hochberg, Z. Williams, K. Shahlaie, N. AuYong, D. B. Rubin, C. Pandarinath, D. M. Brandman, S. D. Stavisky, A generalizable speech neuroprosthesis. bioRxiv [Preprint] (2026). https://doi.org/10.64898/2026.07.23.739430.

15. P. Indefrey, W. J. M. Levelt, The spatial and temporal signatures of word production components. *Cognition* **92**, 101–144 (2004).

16. J. Fridriksson, D.-B. den Ouden, A. E. Hillis, G. Hickok, C. Rorden, A. Basilakos, G. Yourganov, L. Bonilha, Anatomy of aphasia revisited. *Brain* **141**, 848–862 (2018).

17. A. G. Huth, W. A. de Heer, T. L. Griffiths, F. E. Theunissen, J. L. Gallant, Natural speech reveals the semantic maps that tile human cerebral cortex. *Nature* **532**, 453–458 (2016).

18. J. R. Binder, R. H. Desai, W. W. Graves, L. L. Conant, Where Is the Semantic System? A Critical Review and Meta-Analysis of 120 Functional Neuroimaging Studies. *Cereb. Cortex* **19**, 2767–2796 (2009).

19. J. R. Binder, R. H. Desai, The neurobiology of semantic memory. *Trends Cogn. Sci.* **15**, 527–536 (2011).

20. J. Tang, C. Millanski, A. Chen, L. D. Wauters, J. Anders, S. Shamapant, S. M. Wilson, A. G. Huth, M. L. Henry, Decoding concept representations in aphasia after stroke. bioRxiv [Preprint] (2026). https://doi.org/10.64898/2026.04.07.717076.

21. A. M. Swiderski, J. W. Bohland, J. P. Johnson, M. W. Dickey, S. M. Wilson, W. D. Hula, Concept-Level Semantic Representations Remain Decodable in Chronic Post-Stroke Aphasia. bioRxiv [Preprint] (2026). https://doi.org/10.64898/2026.07.24.740313.

22. F. Pereira, B. Lou, B. Pritchett, S. Ritter, S. J. Gershman, N. Kanwisher, M. Botvinick, E. Fedorenko, Toward a universal decoder of linguistic meaning from brain activation. *Nat. Commun.* **9**, 963 (2018).

23. J. Tang, A. LeBel, S. Jain, A. G. Huth, Semantic reconstruction of continuous language from non-invasive brain recordings. *Nat. Neurosci.* **26**, 858–866 (2023).

24. G. D. Landau, D. Jayalath, O. Parker Jones, The Semantic Bottleneck: Leveraging Semantic Representations for Non-Invasive Speech Decoding. arXiv arXiv:2609.10296 [Preprint] (2026). https://doi.org/10.48550/arXiv.2609.10296.

25. T. Horikawa, Mind captioning: Evolving descriptive text of mental content from human brain activity. *Sci. Adv.* **11**, eadw1464 (2025).

26. M. Jamali, B. Grannan, J. Cai, A. R. Khanna, W. Muñoz, I. Caprara, A. C. Paulk, S. S. Cash, E. Fedorenko, Z. M. Williams, Semantic encoding during language comprehension at single-cell resolution. *Nature* **631**, 610–616 (2024).

27. M. Franch, E. A. Mickiewicz, J. L. Belanger, B. Joiner, K. A. Katlowitz, H. Zhu, A. G. Chavez, A. Chericoni, A. M. Goldman, V. Krishnan, A. Maheshwari, D. L. Paulo, E. Bartoli, S. Kemmer, S. T. Piantadosi, N. R. Provenza, J. A. Hennig, S. A. Sheth, B. Y. Hayden, A population code for semantics in human hippocampus. *Nat. Neurosci.* **29**, 3130–3142 (2026).

28. M. Schrimpf, I. A. Blank, G. Tuckute, C. Kauf, E. A. Hosseini, N. Kanwisher, J. B. Tenenbaum, E. Fedorenko, The neural architecture of language: Integrative modeling converges on predictive processing. *Proc. Natl. Acad. Sci.* **118**, e2105646118 (2021).

29. A. Goldstein, Z. Zada, E. Buchnik, M. Schain, A. Price, B. Aubrey, S. A. Nastase, A. Feder, D. Emanuel, A. Cohen, A. Jansen, H. Gazula, G. Choe, A. Rao, C. Kim, C. Casto, L. Fanda, W. Doyle, D. Friedman, P. Dugan, L. Melloni, R. Reichart, S. Devore, A. Flinker, L. Hasenfratz, O. Levy, A. Hassidim, M. Brenner, Y. Matias, K. A. Norman, O. Devinsky, U. Hasson, Shared computational principles for language processing in humans and deep language models. *Nat. Neurosci.* **25**, 369–380 (2022).

30. M. (Lucy) Zhang, J. Lévy, S. d’Ascoli, J. Rapin, F.-X. Alario, P. Bourdillon, S. Pinet, J.-R. King, A hierarchy of dynamic neural codes supports successive linguistic neural representations and coordinates language production in the human brain. *Cell Rep.* **45**, 118426 (2026).

31. J. Cai, Y. Kfir, M. Jamali, H. Huang, Y. J. Kim, S. S. Cash, Z. M. Williams, Mapping the neuronal building blocks of human language with language models. *Nature* **656**, 425–433 (2026).

32. Z. Zada, A. Goldstein, S. Michelmann, E. Simony, A. Price, L. Hasenfratz, E. Barham, A. Zadbood, W. Doyle, D. Friedman, P. Dugan, L. Melloni, S. Devore, A. Flinker, O. Devinsky, S. A. Nastase, U. Hasson, A shared model-based linguistic space for transmitting our thoughts from brain to brain in natural conversations. *Neuron* **112**, 3211-3222.e5 (2024).

33. E. M. Kunz, B. Abramovich Krasa, F. Kamdar, D. T. Avansino, N. Hahn, S. Yoon, A. Singh, S. R. Nason-Tomaszewski, N. S. Card, J. J. Jude, B. G. Jacques, P. H. Bechefsky, C. Iacobacci, L. R. Hochberg, D. B. Rubin, Z. M. Williams, D. M. Brandman, S. D. Stavisky, N. AuYong, C. Pandarinath, S. Druckmann, J. M. Henderson, F. R. Willett, Inner speech in motor cortex and implications for speech neuroprostheses. *Cell* **188**, 4658-4673.e17 (2025).

34. J. Gadonneix, M. Zhang, J. Rapin, L. Evanson, P. Bourdillon, J.-R. King, Temporal structure of the language hierarchy within small cortical patches. arXiv arXiv:2604.03021 [Preprint] (2026). https://doi.org/10.48550/arXiv.2604.03021.

35. C. R. C. Pescatore, H. Zhang, B. Ji, A. E. Hadjinicolaou, A. C. Paulk, J. D. Rolston, R. M. Richardson, Z. M. Williams, J. Cai, S. S. Cash, Decoding semantics from natural speech production using human intracranial EEG. *Commun. Med.*, doi: 10.1038/s43856-026-02011-9 (2026).

36. C. Smith, S. Inchyna, B. Barrentine, R. Kana, D. Basilico, M. Nelson, Decoding and Characterizing the Intracranial Representation of Semantic Information. bioRxiv [Preprint] (2026). https://doi.org/10.64898/2026.07.13.738249.

37. Y. Zhang, M. Li, D. Long, X. Zhang, H. Lin, B. Yang, P. Xie, A. Yang, D. Liu, J. Lin, F. Huang, J. Zhou, Qwen3 Embedding: Advancing Text Embedding and Reranking Through Foundation Models. arXiv arXiv:2506.05176 [Preprint] (2025). https://doi.org/10.48550/arXiv.2506.05176.

38. S. D. Stavisky, F. R. Willett, G. H. Wilson, B. A. Murphy, P. Rezaii, D. T. Avansino, W. D. Memberg, J. P. Miller, R. F. Kirsch, L. R. Hochberg, A. B. Ajiboye, S. Druckmann, K. V. Shenoy, J. M. Henderson, Neural ensemble dynamics in dorsal motor cortex during speech in people with paralysis. *eLife* **8**, e46015 (2019).

39. G. K. Anumanchipalli, J. Chartier, E. F. Chang, Speech synthesis from neural decoding of spoken sentences. *Nature* **568**, 493–498 (2019).

40. D. A. Moses, S. L. Metzger, J. R. Liu, G. K. Anumanchipalli, J. G. Makin, P. F. Sun, J. Chartier, M. E. Dougherty, P. M. Liu, G. M. Abrams, A. Tu-Chan, K. Ganguly, E. F. Chang, Neuroprosthesis for Decoding Speech in a Paralyzed Person with Anarthria. *N. Engl. J. Med.* **385**, 217–227 (2021).

41. J. J. Godfrey, E. C. Holliman, J. McDaniel, “SWITCHBOARD: telephone speech corpus for research and development” in *[Proceedings] ICASSP-92: 1992 IEEE International Conference on Acoustics, Speech, and Signal Processing* (IEEE Computer Society, 1992; https://ieeexplore.ieee.org/document/225858)vol. 1, pp. 517–520.

42. S. R. Bowman, L. Vilnis, O. Vinyals, A. Dai, R. Jozefowicz, S. Bengio, “Generating Sentences from a Continuous Space” in *Proceedings of The 20th SIGNLL Conference on Computational Natural Language Learning* (Association for Computational Linguistics, 2016; https://doi.org/10.18653/v1/k16-1002), pp. 10–21.

43. C. Li, X. Gao, Y. Li, B. Peng, X. Li, Y. Zhang, J. Gao, “Optimus: Organizing Sentences via Pre-trained Modeling of a Latent Space” in *Proceedings of the 2020 Conference on Empirical Methods in Natural Language Processing (EMNLP)*, B. Webber, T. Cohn, Y. He, Y. Liu, Eds. (Association for Computational Linguistics, Online, 2020; https://aclanthology.org/2020.emnlp-main.378/), pp. 4678–4699.

44. T. Zhang, V. Kishore, F. Wu, K. Q. Weinberger, Y. Artzi, “BERTScore: Evaluating Text Generation with BERT” in *International Conference on Learning Representations* (2020; https://arxiv.org/abs/1904.09675).

45. H. Levi-Aharoni, J. J. Jude, S. Haro, A. J. Acosta, S. B. Allcroft, M. C. Ottenhoff, N. S. Card, M. Wairagkar, C. Iacobacci, A. L. Pritchard, B. Richards, D. M. Brandman, S. D. Stavisky, N. Au Yong, C. Pandarinath, A. C. Paulk, P. N. Hadar, J. Li, Z. M. Williams, S. S. Cash, J. D. Simeral, L. R. Hochberg, D. B. Rubin, Sentence-level neural dynamics in speech motor cortex. bioRxiv [Preprint] (2026). https://doi.org/10.64898/2026.11.10.765804.

46. X. Hou, C. Iacobacci, N. S. Card, M. Wairagkar, T. Singer-Clark, E. M. Kunz, C. Fan, F. Kamdar, N. Hahn, L. R. Hochberg, J. M. Henderson, F. R. Willett, D. M. Brandman, S. D. Stavisky, Error encoding in human speech motor cortex. bioRxiv [Preprint] (2025). https://doi.org/10.1101/2025.06.07.658426.

47. M. Gibson, R. Newman-Norlund, L. Bonilha, J. Fridriksson, G. Hickok, A. E. Hillis, D.-B. den Ouden, C. Rorden, The Aphasia Recovery Cohort, an open-source chronic stroke repository. *Sci. Data* **11**, 981 (2024).

48. A. Singh, T. Thomas, J. Li, G. Hickok, X. Pitkow, N. Tandon, Transfer learning via distributed brain recordings enables reliable speech decoding. *Nat. Commun.* **16**, 8749 (2025).

49. Z. Spalding, S. Duraivel, S. Rahimpour, C. Wang, K. Barth, C. Schmitz, S. P. Lad, A. H. Friedman, D. G. Southwell, J. Viventi, G. B. Cogan, Shared latent representations of speech production for cross-patient speech decoding. *Nat. Commun.* **17**, 8716 (2026).

50. Z. Zada, S. A. Nastase, S. Speer, L. Mwilambwe-Tshilobo, L. Tsoi, S. M. Burns, E. Falk, U. Hasson, D. I. Tamir, Linguistic coupling between neural systems for speech production and comprehension during real-time dyadic conversations. *Neuron* **114**, 774-787.e5 (2026).

51. D. Young, F. Willett, W. D. Memberg, B. Murphy, B. Walter, J. Sweet, J. Miller, L. R. Hochberg, R. F. Kirsch, A. B. Ajiboye, Signal processing methods for reducing artifacts in microelectrode brain recordings caused by functional electrical stimulation. *J. Neural Eng.* **15**, 026014 (2018).

52. F. J. Anscombe, The transformation of Poisson, binomial and negative-binomial data. *Biometrika* **35**, 246–254 (1948).

53. A. Vaswani, N. Shazeer, N. Parmar, J. Uszkoreit, L. Jones, A. N. Gomez, Ł. Kaiser, I. Polosukhin, “Attention is All you Need” in *Advances in Neural Information Processing Systems* (Curran Associates, Inc., 2017; https://proceedings.neurips.cc/paper_files/paper/2017/hash/3f5ee243547dee91fbd053c1c4a845aa-Abstract.html)vol. 30.

54. A. Yang, A. Li, B. Yang, B. Zhang, B. Hui, B. Zheng, B. Yu, C. Gao, C. Huang, C. Lv, C. Zheng, D. Liu, F. Zhou, F. Huang, F. Hu, H. Ge, H. Wei, H. Lin, J. Tang, J. Yang, J. Tu, J. Zhang, J. Yang, J. Yang, J. Zhou, J. Zhou, J. Lin, K. Dang, K. Bao, K. Yang, L. Yu, L. Deng, M. Li, M. Xue, M. Li, P. Zhang, P. Wang, Q. Zhu, R. Men, R. Gao, S. Liu, S. Luo, T. Li, T. Tang, W. Yin, X. Ren, X. Wang, X. Zhang, X. Ren, Y. Fan, Y. Su, Y. Zhang, Y. Zhang, Y. Wan, Y. Liu, Z. Wang, Z. Cui, Z. Zhang, Z. Zhou, Z. Qiu, Qwen3 Technical Report. arXiv arXiv:2505.09388 [Preprint] (2025). https://doi.org/10.48550/arXiv.2505.09388.

55. N. Shazeer, GLU Variants Improve Transformer. arXiv arXiv:2002.05202 [Preprint] (2020). https://doi.org/10.48550/arXiv.2002.05202.

56. J. Su, M. Ahmed, Y. Lu, S. Pan, W. Bo, Y. Liu, RoFormer: Enhanced transformer with Rotary Position Embedding. *Neurocomputing* **568**, 127063 (2024).

57. B. Zhang, R. Sennrich, “Root Mean Square Layer Normalization” in *Advances in Neural Information Processing Systems* (Curran Associates, Inc., 2019; https://papers.nips.cc/paper/2019/hash/1e8a19426224ca89e83cef47f1e7f53b-Abstract.html)vol. 32.

58. A. Conneau, G. Kruszewski, G. Lample, L. Barrault, M. Baroni, “What you can cram into a single $&!#* vector: Probing sentence embeddings for linguistic properties” in *Proceedings*

*of the 56th Annual Meeting of the Association for Computational Linguistics (Volume 1: Long Papers)* (Association for Computational Linguistics, 2018; https://doi.org/10.18653/v1/p18-1198), pp. 2126–2136.

59. G. Huang, Y. Sun, Z. Liu, D. Sedra, K. Q. Weinberger, “Deep Networks with Stochastic Depth” in *Computer Vision – ECCV 2016* (Springer International Publishing, Cham, 2016; https://doi.org/10.1007/978-3-319-46493-0_39)*Lecture Notes in Computer Science*, pp. 646–661.

60. D. S. Park, W. Chan, Y. Zhang, C.-C. Chiu, B. Zoph, E. D. Cubuk, Q. V. Le, “SpecAugment: A Simple Data Augmentation Method for Automatic Speech Recognition” in *Interspeech 2019* (2019; http://arxiv.org/abs/1904.08779), pp. 2613–2617.

61. H. Zhang, M. Cisse, Y. N. Dauphin, D. Lopez-Paz, “mixup: Beyond Empirical Risk Minimization” in *International Conference on Learning Representations* (2018; https://arxiv.org/abs/1710.09412).

62. A. Radford, J. Wu, R. Child, D. Luan, D. Amodei, I. Sutskever, Language Models are Unsupervised Multitask Learners (2019).

63. I. Loshchilov, F. Hutter, “Decoupled Weight Decay Regularization” in *International Conference on Learning Representations (ICLR 2019)* (OpenReview.net, 2019; https://openreview.net/forum?id=Bkg6RiCqY7).

64. K. Jordan, Y. Jin, V. Boza, J. You, F. Cesista, L. Newhouse, J. Bernstein, Muon: An optimizer for hidden layers in neural networks, *Keller Jordan blog* (2024). https://kellerjordan.github.io/posts/muon/.

65. A. Paszke, S. Gross, F. Massa, A. Lerer, J. Bradbury, G. Chanan, T. Killeen, Z. Lin, N. Gimelshein, L. Antiga, A. Desmaison, A. Kopf, E. Yang, Z. DeVito, M. Raison, A. Tejani, S. Chilamkurthy, B. Steiner, L. Fang, J. Bai, S. Chintala, “PyTorch: An Imperative Style, High-Performance Deep Learning Library” in *Advances in Neural Information Processing Systems* (Curran Associates, Inc., 2019; https://proceedings.neurips.cc/paper_files/paper/2019/hash/bdbca288fee7f92f2bfa9f7012727740-Abstract.html)vol. 32.

66. D. P. Kingma, M. Welling, “Auto-Encoding Variational Bayes” in *International Conference on Learning Representations* (2014; https://arxiv.org/abs/1312.6114).

67. Y. Zhang, D. S. Carvalho, I. Pratt-Hartmann, A. Freitas, LlaMaVAE: Guiding Large Language Model Generation via Continuous Latent Sentence Spaces. arXiv arXiv:2312.13208 [Preprint] (2023). https://doi.org/10.48550/arXiv.2312.13208.

68. D. Carvalho, Y. Zhang, H. Unsworth, A. Freitas, “LangVAE and LangSpace: Building and Probing for Language Model VAEs” in *Proceedings of the 2025 Conference on Empirical Methods in Natural Language Processing: System Demonstrations* (Association for Computational Linguistics, 2025; https://doi.org/10.18653/v1/2025.emnlp-demos.57), pp. 749–759.

69. D. P. Kingma, T. Salimans, R. Jozefowicz, X. Chen, I. Sutskever, M. Welling, “Improving Variational Inference with Inverse Autoregressive Flow” in *Advances in Neural Information Processing Systems 29* (2016; https://arxiv.org/abs/1606.04934).

70. A. Holtzman, J. Buys, L. Du, M. Forbes, Y. Choi, “The Curious Case of Neural Text Degeneration” in *International Conference on Learning Representations* (2020; https://arxiv.org/abs/1904.09751).

71. Z. Shao, P. Wang, Q. Zhu, R. Xu, J. Song, X. Bi, H. Zhang, M. Zhang, Y. K. Li, Y. Wu, D. Guo, DeepSeekMath: Pushing the Limits of Mathematical Reasoning in Open Language Models. arXiv arXiv:2402.03300 [Preprint] (2024). https://doi.org/10.48550/arXiv.2402.03300.

72. S. Zhang, E. Dinan, J. Urbanek, A. Szlam, D. Kiela, J. Weston, “Personalizing Dialogue Agents: I have a dog, do you have pets too?” in *Proceedings of the 56th Annual Meeting of the Association for Computational Linguistics (Volume 1: Long Papers)* (Association for Computational Linguistics, 2018; https://doi.org/10.18653/v1/p18-1205), pp. 2204–2213.

73. Y. Li, H. Su, X. Shen, W. Li, Z. Cao, S. Niu, “DailyDialog: A Manually Labelled Multi-turn Dialogue Dataset” in *Proceedings of the Eighth International Joint Conference on Natural Language Processing (Volume 1: Long Papers)* (Asian Federation of Natural Language Processing, Taipei, Taiwan, 2017; https://aclanthology.org/I17-1099/), pp. 986–995.

74. H. Rashkin, E. M. Smith, M. Li, Y.-L. Boureau, “Towards Empathetic Open-domain Conversation Models: A New Benchmark and Dataset” in *Proceedings of the 57th Annual Meeting of the Association for Computational Linguistics* (Association for Computational Linguistics, 2019; https://doi.org/10.18653/v1/p19-1534), pp. 5370–5381.

75. E. M. Smith, M. Williamson, K. Shuster, J. Weston, Y.-L. Boureau, “Can You Put it All Together: Evaluating Conversational Agents’ Ability to Blend Skills” in *Proceedings of the 58th Annual Meeting of the Association for Computational Linguistics* (Association for Computational Linguistics, 2020; https://doi.org/10.18653/v1/2020.acl-main.183), pp. 2021–2030.

76. H. Kim, J. Hessel, L. Jiang, P. West, X. Lu, Y. Yu, P. Zhou, R. Bras, M. Alikhani, G. Kim, M. Sap, Y. Choi, “SODA: Million-scale Dialogue Distillation with Social Commonsense Contextualization” in *Proceedings of the 2023 Conference on Empirical Methods in Natural Language Processing* (Association for Computational Linguistics, 2023; https://doi.org/10.18653/v1/2023.emnlp-main.799), pp. 12930–12949.

77. A. Gokaslan, V. Cohen, OpenWebText Corpus, (2019); http://Skylion007.github.io/OpenWebTextCorpus.

78. H. Fu, C. Li, X. Liu, J. Gao, A. Celikyilmaz, L. Carin, “Cyclical Annealing Schedule: A Simple Approach to Mitigating KL Vanishing” in *Proceedings of the 2019 Conference of the North American Chapter of the Association for Computational Linguistics: Human Language Technologies, Volume 1 (Long and Short Papers)* (Association for Computational Linguistics, 2019; https://doi.org/10.18653/v1/n19-1021), pp. 240–250.

79. A. Graves, S. Fernández, F. Gomez, J. Schmidhuber, “Connectionist temporal classification: labelling unsegmented sequence data with recurrent neural networks” in *Proceedings of the 23rd International Conference on Machine Learning* (Association for Computing Machinery, New York, NY, USA, 2006; https://doi.org/10.1145/1143844.1143891)*ICML ’06*, pp. 369–376.

80. The CMU Pronouncing Dictionary (1993). http://www.speech.cs.cmu.edu/cgi-bin/cmudict.

81. K. Park, J. Kim, g2pE, GitHub (2019); https://github.com/Kyubyong/g2p.

82. M. Honnibal, I. Montani, S. Van Landeghem, A. Boyd, spaCy: Industrial-strength Natural Language Processing in Python, Zenodo (2020); https://doi.org/10.5281/zenodo.1212303.

83. M. J. Nelson, I. El Karoui, K. Giber, X. Yang, L. Cohen, H. Koopman, S. S. Cash, L. Naccache, J. T. Hale, C. Pallier, S. Dehaene, Neurophysiological dynamics of phrase-structure building during sentence processing. *Proc. Natl. Acad. Sci.* **114**, E3669–E3678 (2017).

84. P. Qi, Y. Zhang, Y. Zhang, J. Bolton, C. D. Manning, “Stanza: A Python Natural Language Processing Toolkit for Many Human Languages” in *Proceedings of the 58th Annual Meeting of the Association for Computational Linguistics: System Demonstrations* (Association for Computational Linguistics, 2020; https://doi.org/10.18653/v1/2020.acl-demos.14), pp. 101–108.

85. V. Benara, C. Singh, J. Morris, R. Antonello, I. Stoica, A. Huth, J. Gao, “Crafting Interpretable Embeddings for Language Neuroscience by Asking LLMs Questions” in *Advances in Neural Information Processing Systems 37* (Neural Information Processing Systems Foundation, Inc. (NeurIPS), 2024; https://doi.org/10.52202/079017-3944), pp. 124137–124162.

86. Gemma Team, Gemma 4 Technical Report. arXiv arXiv:2607.02770 [Preprint] (2026). https://doi.org/10.48550/arXiv.2607.02770.

87. A. H. Liu, K. Khandelwal, S. Subramanian, V. Jouault, A. Rastogi, A. Sadé, A. Jeffares, A. Jiang, A. Cahill, A. Gavaudan, A. Sablayrolles, A. Héliou, A. You, A. Ehrenberg, A. Lo, A. Eliseev, A. Calvi, A. Sooriyarachchi, B. Bout, B. Rozière, B. D. Monicault, C. Lanfranchi, C. Barreau, C. Courtot, D. Grattarola, D. Dabert, D. de las Casas, E. Chane-Sane, F. Ahmed, G. Berrada, G. Ecrepont, G. Guinet, G. Novikov, G. Kunsch, G. Lample, G. Martin, G. Gupta, J. Ludziejewski, J. Rute, J. Studnia, J. Amar, J. Delas, J. S. Roberts, K. Yadav, K. Chandu, K. Jain, L. Aitchison, L. Fainsin, L. Blier, L. Zhao, L. Martin, L. Saulnier, L. Gao, M. Buyl, M. Jennings, M. Pellat, M. Prins, M. Poirée, M. Guillaumin, M. Dinot, M. Futeral, M. Darrin, M. Augustin, M. Chiquier, M. Schimpf, N. Grinsztajn, N. Gupta, N. Raghuraman, O. Bousquet, O. Duchenne, P. Wang, P. von Platen, P. Jacob, P. Wambergue, P. Kurylowicz, P. R. Muddireddy, P. Chagniot, P. Stock, P. Agrawal, Q. Torroba, R. Sauvestre, R. Soletskyi, R. Menneer, S. Vaze, S. Barry, S. Gandhi, S. Waghjale, S. Gandhi, S. Ghosh, S. Mishra, S. Aithal, S. Antoniak, T. L. Scao, T. Cachet, T. S. Sorg, T. Lavril, T. N. Saada, T. Chabal, T. Foubert, T. Robert, T. Wang, T. Lawson, T. Bewley, T. Bewley, T. Edwards, U. Jamil, U. Tomasini, V. Nemychnikova, V. Phung, V. Maladière, V. Richard, W. Bouaziz, W.-D. Li, W. Marshall, X. Li, X. Yang, Y. E. Ouahidi, Y. Wang, Y. Tang, Z. Ramzi, Ministral 3. arXiv arXiv:2601.08584 [Preprint] (2026). https://doi.org/10.48550/arXiv.2601.08584.

88. T. Dupré la Tour, M. Eickenberg, A. O. Nunez-Elizalde, J. L. Gallant, Feature-space selection with banded ridge regression. *NeuroImage* **264**, 119728 (2022).

89. T. Sellam, D. Das, A. Parikh, “BLEURT: Learning Robust Metrics for Text Generation” in *Proceedings of the 58th Annual Meeting of the Association for Computational Linguistics* (Association for Computational Linguistics, 2020; https://doi.org/10.18653/v1/2020.acl-main.704), pp. 7881–7892.

90. N. Reimers, I. Gurevych, “Sentence-BERT: Sentence Embeddings using Siamese BERT-Networks” in *Proceedings of the 2019 Conference on Empirical Methods in Natural Language Processing and the 9th International Joint Conference on Natural Language Processing (EMNLP-IJCNLP)* (Association for Computational Linguistics, 2019; https://doi.org/10.18653/v1/d19-1410), pp. 3980–3990.

91. K. Papineni, S. Roukos, T. Ward, W.-J. Zhu, “BLEU: a method for automatic evaluation of machine translation” in *Proceedings of the 40th Annual Meeting on Association for Computational Linguistics - ACL ’02* (Association for Computational Linguistics, 2002; https://doi.org/10.3115/1073083.1073135), pp. 311–318.

92. Y. H. Ali, K. Bodkin, M. Rigotti-Thompson, K. Patel, N. S. Card, B. Bhaduri, S. R. Nason-Tomaszewski, D. M. Mifsud, X. Hou, C. Nicolas, S. Allcroft, L. R. Hochberg, N. Au Yong, S. D. Stavisky, L. E. Miller, D. M. Brandman, C. Pandarinath, BRAND: a platform for closed-loop experiments with deep network models. *J. Neural Eng.* **21**, 026046 (2024).